\documentclass[aps,pra,twocolumn,amsmath,floatfix]{revtex4-2}

\usepackage{amsmath,amsfonts,amssymb,mathrsfs}
\usepackage{amsthm,amsbsy}
\usepackage{graphicx}
\usepackage{hyperref}

\hypersetup{
    colorlinks=true,
    citecolor=blue,
    linkcolor=blue,
    urlcolor=blue
}

\newcommand{\tr}{\operatorname{Tr}}
\newcommand{\diag}{\operatorname{diag}}

\newcommand{\sdsfigure}[2][]{%
  \IfFileExists{#2}{\includegraphics[#1]{#2}}{%
    \PackageWarning{SdS}{Figure file #2 missing}%
    \fbox{\strut\footnotesize Missing figure: \texttt{\detokenize{#2}}}}}

\begin{document}

\title{Nonadditivity of tripartite interaction information
in Schwarzschild--de Sitter spacetime}

\author{Guosen Ma$^{1, \ast}$, Fang Rao$^{1, \ast}$, Xiaofen Huang$^{1, \dag}$}
\affiliation{
  $^{1}$ School of Mathematics and Statistics, Hainan Normal University, Haikou, 571158, China\\
  $^{\ast}$ These authors contributed equally to this work.\\
  $^{\dag}$ Correspondence to: huangxf1206@163.com
}

\begin{abstract}
We investigate how independent local Bogoliubov
transformations associated with the black hole and
cosmological horizons of Schwarzschild--de Sitter
spacetime jointly affect tripartite correlations.
For a pure three-mode input and independent vacuum
auxiliary modes, we show that the R\'enyi-2 interaction
information of the reference and both partner modes
equals the sum of the retained values with each
amplifier acting alone minus the retained value with
both amplifiers active.
For a symmetric Gaussian input at nonzero squeezing,
we prove that this deviation from additivity is
strictly positive and increases with either gain
when both gains exceed unity.
We further determine the ordering of the interaction
information among the four tripartite reductions.
At fixed black hole mass and equal positive Killing
frequencies, the maxima involving both partners and
those involving the retained black hole mode and the
cosmological partner lie below and above the
cosmological temperature maximum, respectively.
Their exponential decay at high equal frequencies
is governed by the sum of the inverse horizon
temperatures and the inverse cosmological temperature,
respectively.
Adjusting the frequency ratio can restore exchange
symmetry between the mixed reductions without
eliminating nonadditivity.
\end{abstract}

\maketitle
\raggedbottom 

\section{Introduction}
\label{sec:introduction}

Event horizons causally separate regions of spacetime
and restrict access to correlations between quantum
field modes. In Schwarzschild spacetime, the redistribution
of correlations across the event horizon has been
investigated for scalar and Dirac
fields~\cite{AdessoFuentes2009,WangPanJing2010}.
For continuous variable systems, the covariance matrix
formalism has been used to characterize Gaussian steering
and multipartite entanglement in curved
spacetimes~\cite{Wang2016PRD,Wang2020PLB,Wu2025PLB,Mi2026}.
These studies can be connected to quantum channel theory:
with a suitable choice of modes and a vacuum auxiliary
mode, the Bogoliubov transformation of a retained bosonic
mode is described by a quantum-limited Gaussian
amplifier~\cite{Weedbrook2012,BradlerAdami2015,Ahn2018}.
The channel description also allows correlation
redistribution in spacetimes with multiple horizons
to be examined.

Schwarzschild--de Sitter (SdS) spacetime contains a
black hole horizon and a cosmological horizon with
different temperatures in the nondegenerate
regime~\cite{GibbonsHawking1977,BoussoHawking1996}.
Their unequal surface gravities with respect to the
same static Killing flow preclude a common thermal
equilibrium state regular at both
horizons~\cite{KayWald1991,ChoudhuryPadmanabhan2007,BrumJoras2015}.
Using a construction in which the two horizons are
thermally isolated, Bhattacharya and Joshi studied
bipartite entanglement and mutual
information~\cite{BhattacharyaJoshi2022}, while Wu
\emph{et al.} investigated Gaussian
steering~\cite{Wu2024}.
Multipartite entanglement and nonlocal correlations
have also been examined in this
spacetime~\cite{Liu2023,Wu2024EPJC,Yao2025,HuangLiu2025}.
Although the local horizon transformations are
independent in the thermally isolated model,
their effects on an initially correlated state
need not be additive.
Understanding how their individual contributions
combine is particularly relevant in SdS spacetime,
where both horizon temperatures are constrained
by the same geometry.

Tripartite interaction information~\cite{McGill1954}
compares the sum of the mutual informations that a
reference shares with two modes individually with
the mutual information that it shares with them jointly.
It is therefore suited to examining the combined
response of two local channels.
For Gaussian states, the R\'enyi-2 entropy satisfies
strong subadditivity and can be evaluated directly
from the covariance
matrix~\cite{Adesso2012,AdessoSimon2016}.
Its log-determinant form also allows conditional
correlations to be analyzed through Schur
complements~\cite{Lami2016,Lami2017}.
In Schwarzschild spacetime, Ma \emph{et al.}
established a complementarity relation among the
interaction information of four tripartite
reductions sharing a common reference
mode~\cite{Ma2026}.
Although this relation follows from global purity,
it does not identify the deviation from additivity
of the retained modes or determine its dependence
on the individual channel gains.

In this work, we consider a pure three-mode input
with an isolated reference and two signal modes
undergoing independent Bogoliubov transformations
associated with the two horizons.
We establish an exact relation that identifies the
interaction information involving both partner modes
with the deviation from additivity involving both
retained modes.
This relation allows the former to be reconstructed
from retained states prepared at three different
gain settings.
For a symmetric Gaussian input at nonzero squeezing,
we prove the strict positivity and monotonicity of
the deviation with respect to the gains and determine
the ordering of the four tripartite reductions.
At fixed black hole mass and a common positive
Killing frequency, the information involving both
partners attains its maximum below the cosmological
temperature maximum, whereas that involving the
retained black hole mode and the cosmological
partner attains its maximum above it.
In the high frequency limit, the position of the
former maximum is governed by a weighted sum of
the inverse horizon temperatures.
Adjusting the two mode frequencies restores exchange
symmetry between the mixed reductions without
eliminating nonadditivity.

\section{Physical model}
\label{sec:physical_model}

We consider two bosonic field modes, $B$ and $C$,
associated with the black hole and cosmological horizons
of Schwarzschild--de Sitter (SdS) spacetime, respectively.
A third mode, $A$, serves as a reference and remains
unaffected by either horizon transformation.

\subsection{Schwarzschild--de Sitter geometry}
\label{subsec:geometry}

In units $G=\hbar=c=k_{\mathrm B}=1$,
the four-dimensional SdS metric is
\begin{equation}
    ds^2=-f(r)dt^2+\frac{dr^2}{f(r)}
    +r^2d\Omega_2^2,
    \label{eq:metric}
\end{equation}
where $d\Omega_2^2=d\theta^2+\sin^2\theta\,d\phi^2$
and
\begin{equation}
    f(r)=1-\frac{2M}{r}-\frac{\Lambda r^2}{3}.
    \label{eq:f}
\end{equation}
Here $M$ is the geometric mass parameter and
$\Lambda$ is the cosmological constant.

For $M>0$, $\Lambda>0$, and $0<9M^2\Lambda<1$,
the equation $f(r)=0$ has two positive roots,
$r_b<r_c$, corresponding to the black hole and
cosmological horizons, respectively.
The region $r_b<r<r_c$ is static, with $f(r)>0$.
The third root is $-(r_b+r_c)$, so that
\begin{equation}
    f(r)=-\frac{\Lambda}{3r}
    (r-r_b)(r-r_c)(r+r_b+r_c).
    \label{eq:f_factorized}
\end{equation}
The horizon radii satisfy
$r_b^2+r_br_c+r_c^2=3/\Lambda$.

With respect to the Killing vector $\partial_t$,
the positive surface gravities are
\begin{align}
    \kappa_b
    &=\frac{f'(r_b)}{2}
    =\frac{1-\Lambda r_b^2}{2r_b},
    \nonumber\\
    \kappa_c
    &=-\frac{f'(r_c)}{2}
    =\frac{\Lambda r_c^2-1}{2r_c},
    \label{eq:surface_gravities}
\end{align}
where a prime denotes differentiation with respect to $r$.
The corresponding horizon temperatures are
\cite{GibbonsHawking1977}
\begin{equation}
    T_b=\frac{\kappa_b}{2\pi},
    \qquad
    T_c=\frac{\kappa_c}{2\pi}.
    \label{eq:temperatures}
\end{equation}
Using Eq.~\eqref{eq:f_factorized}, we obtain
\begin{equation}
    \kappa_b-\kappa_c
    =
    \frac{\Lambda(r_c-r_b)^2(r_b+r_c)}
    {6r_br_c}>0.
    \label{eq:temperature_inequality}
\end{equation}
Thus, $T_b>T_c$ throughout the nondegenerate regime,
with both temperatures determined by $M$ and $\Lambda$.

For a static observer at $r_o\in(r_b,r_c)$,
the proper time satisfies
$d\tau=\sqrt{f(r_o)}\,dt$.
Within the local thermal description of horizon $h$,
the frequency and temperature are rescaled as
$\omega_{\mathrm{loc}}=\omega/\sqrt{f(r_o)}$ and
$T_{h,\mathrm{loc}}=T_h/\sqrt{f(r_o)}$, respectively.
Their ratio is therefore invariant under
this rescaling:
\begin{equation}
    \frac{\omega_{\mathrm{loc}}}{T_{h,\mathrm{loc}}}
    =\frac{\omega}{T_h},
    \qquad h\in\{b,c\}.
    \label{eq:frequency_temperature_ratio}
\end{equation}
These local thermal descriptions do not imply
global thermal equilibrium between the two horizons.
Unless otherwise stated, we use positive Killing
frequencies defined with respect to $\partial_t$.
Holding these frequencies fixed as the geometry varies
is generally distinct from holding the locally measured
frequencies fixed.

\subsection{Field modes and independent horizon transformations}
\label{subsec:field}
\label{subsec:inputs}
\label{subsec:bogoliubov}
\label{subsec:independence}

We consider a free, massless, minimally coupled scalar
field in SdS spacetime.
Near either nondegenerate horizon, the effective
radial potential $V_\ell(r)$ vanishes
(Appendix~\ref{app:field_modes}).
For $|V_\ell(r)|/\omega^2\ll1$, the radial and temporal
dependence of the field modes approaches
\begin{equation}
    e^{-i\omega(t-r_*)},
    \qquad
    e^{-i\omega(t+r_*)},
    \label{eq:near_horizon_modes}
\end{equation}
where the tortoise coordinate $r_*$ is defined by
$dr_*/dr=1/f(r)$.

Away from the horizons, the radial potential generally
induces scattering between ingoing and outgoing modes
\cite{QiuTraschen2020,deCesare2026}.
The independence of the two horizon sectors therefore
requires an additional assumption.
Following Refs.~\cite{BhattacharyaJoshi2022,Wu2024},
we adopt an idealized configuration in which an opaque
interface separates the static region into two
subregions, each associated with one horizon.
We neglect both propagation between the subregions
and modifications of the local mode structure caused
by the interface.
For field states and propagation in the extended SdS
spacetime, see Refs.~\cite{BrumJoras2015,Bhattacharya2018,
AndersonTraschen2022}.

The signal modes $B$ and $C$ are selected from the
local analytic mode bases of their respective horizons
and labelled by positive Killing frequency parameters
$\omega_b$ and $\omega_c$.
For wave packets of finite bandwidth, we assume that
the Bogoliubov coefficients vary little over their
frequency range and that coupling to modes outside
the selected pairs is negligible
\cite{Bruschi2010,ShibuyaSugishita2025}.

\begin{figure*}[!tp]
    \centering
    \sdsfigure[width=\textwidth]{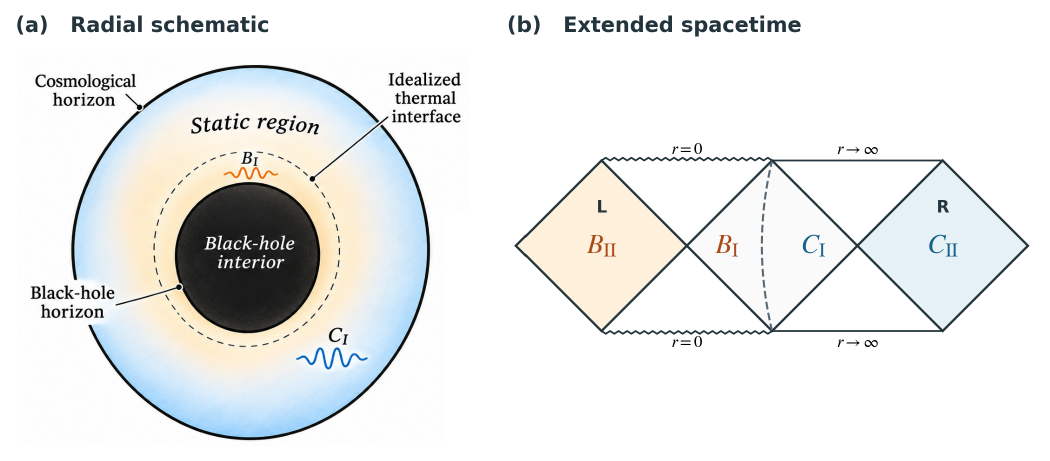}
    \caption{Horizon geometry and mode pairs in
    Schwarzschild--de Sitter spacetime.
    (a) The retained modes $B_{\mathrm I}$ and
    $C_{\mathrm I}$ are associated with the black hole
    and cosmological horizons, respectively.
    (b) Their partners $B_{\mathrm{II}}$ and
    $C_{\mathrm{II}}$ occupy wedges $L$ and $R$,
    respectively, in the local extensions shown.
    Dashed lines indicate the idealized thermal interface.}
    \label{fig:sds_mode_regions}
\end{figure*}

Figure~\ref{fig:sds_mode_regions} shows the mode arrangement.
The retained outputs $B_{\mathrm I}$ and $C_{\mathrm I}$
are accessible in their respective static subregions,
whereas their partners $B_{\mathrm{II}}$ and
$C_{\mathrm{II}}$ are not.
Joint correlations are defined at the state level;
comparing local measurement records requires classical
communication outside the present model.

For each horizon, introduce an auxiliary analytic
input mode $E_h$, with $h\in\{b,c\}$.
The signal annihilation operators are $a_b=a_B$
and $a_c=a_C$, and the auxiliary operators are
$e_h=a_{E_h}$.
The selected modes satisfy
\begin{align}
    [a_h,a_k^\dagger]&=\delta_{hk},
    &
    [e_h,e_k^\dagger]&=\delta_{hk},
    \nonumber\\
    [a_h,e_k]&=0,
    &
    [a_h,e_k^\dagger]&=0,
    \label{eq:CCR}
\end{align}
with all annihilation operators mutually commuting.

Let $\rho_{ABC}^{(0)}$ denote the pure three-mode
Gaussian input state.
We assume independent vacuum auxiliaries, uncorrelated
with $ABC$, so that
\begin{equation}
    \rho_{\mathrm{in}}
    =
    \rho_{ABC}^{(0)}
    \otimes |0\rangle_{E_b}\langle0|
    \otimes |0\rangle_{E_c}\langle0|.
    \label{eq:input}
\end{equation}
This factorization concerns only the selected modes,
not the complete field state.

After absorbing the phases into the mode definitions,
the local bosonic Bogoliubov transformation is
\cite{BhattacharyaJoshi2022,Wu2024}
\begin{align}
    a_h
    &=\cosh\eta_h\,d_{h,\mathrm I}
    -\sinh\eta_h\,d_{h,\mathrm{II}}^\dagger,
    \nonumber\\
    e_h
    &=\cosh\eta_h\,d_{h,\mathrm{II}}
    -\sinh\eta_h\,d_{h,\mathrm I}^\dagger,
    \label{eq:bog_inverse}
\end{align}
where $\eta_h\geq0$, and $d_{h,\mathrm I}$ and
$d_{h,\mathrm{II}}$ annihilate the retained output
and its partner, respectively.
The thermal coefficients satisfy
\begin{equation}
    \tanh^2\eta_h
    =e^{-2\pi\omega_h/\kappa_h}
    =e^{-\omega_h/T_h}.
    \label{eq:thermal_ratio}
\end{equation}
Introducing $q_h=e^{-\omega_h/T_h}$,
we define the gain
\begin{equation}
    G_h=\cosh^2\eta_h
    =\frac{1}{1-q_h},
    \qquad
    \sinh^2\eta_h=G_h-1.
    \label{eq:gain}
\end{equation}
At fixed frequency, $G_h$ increases with $T_h$.
For equal frequencies, Eq.~\eqref{eq:temperature_inequality}
implies $G_b>G_c$.

The transformation in Eq.~\eqref{eq:bog_inverse}
corresponds to the two-mode squeezing unitary
\begin{equation}
    U_h=\exp(\eta_hK_h),
    \qquad
    K_h=a_h^\dagger e_h^\dagger-a_he_h.
    \label{eq:two_mode_unitary}
\end{equation}
Since the generators act on distinct mode pairs,
$[K_b,K_c]=0$ and $[U_b,U_c]=0$.
In the grouped order $A$, $(B,E_b)$, and $(C,E_c)$,
the total unitary is
\begin{equation}
    U=I_A\otimes U_b\otimes U_c.
    \label{eq:total_unitary}
\end{equation}
The five-mode output state is therefore
\begin{equation}
    \rho_{AB_{\mathrm I}B_{\mathrm{II}}
    C_{\mathrm I}C_{\mathrm{II}}}
    =U\rho_{\mathrm{in}}U^\dagger.
    \label{eq:five_mode_output}
\end{equation}
The global output remains pure because both the
initial signal and reference state and the auxiliary
vacua are pure.

\subsection{Gaussian channel representation}
\label{subsec:covariance}
\label{subsec:scope}

Tracing over the partner of each horizon defines
a quantum channel
\begin{equation}
    \mathcal A_h(\rho)
    =
    \operatorname{Tr}_{h,\mathrm{II}}
    \left[
        U_h\left(
            \rho\otimes|0\rangle_{E_h}\langle0|
        \right)U_h^\dagger
    \right].
    \label{eq:local_channel}
\end{equation}
Tracing over the retained output instead gives the
complementary channel
\cite{Holevo2007Complementary}.
The independent auxiliary vacua and the product
unitary yield
\begin{equation}
    \rho_{AB_{\mathrm I}C_{\mathrm I}}
    =
    \left(
        \operatorname{id}_A\otimes
        \mathcal A_b\otimes\mathcal A_c
    \right)
    \left(\rho_{ABC}^{(0)}\right).
    \label{eq:product_channel}
\end{equation}
This product representation does not require the
initial signal and reference state to factorize.
Correlations between the auxiliary inputs would
generally invalidate it, even if the local
unitaries commute.

With a vacuum auxiliary, a signal input of mean
occupation $n_{\mathrm{in}}$ gives an output
occupation $G_hn_{\mathrm{in}}+G_h-1$.
For a vacuum signal input, the retained output
is thermal, with mean occupation
\begin{equation}
    \overline n_h
    =G_h-1
    =\frac{1}{e^{\omega_h/T_h}-1},
    \label{eq:occupation}
\end{equation}
as derived in Appendix~\ref{app:field_modes}.

We use the quadratures $x=a+a^\dagger$ and
$p=-i(a-a^\dagger)$, satisfying $[x,p]=2i$.
For a quadrature vector $R$, the covariance matrix
is defined by
\begin{equation}
    \sigma_{jk}
    =
    \frac{1}{2}\langle R_jR_k+R_kR_j\rangle
    -\langle R_j\rangle\langle R_k\rangle.
    \label{eq:covariance_definition}
\end{equation}
In this convention, the vacuum covariance matrix
is $I_2$, and a physical $n$-mode covariance matrix
satisfies
\begin{equation}
    \sigma+i\Omega_n\geq0,
    \qquad
    \Omega_n=
    \bigoplus_{j=1}^{n}
    \begin{pmatrix}
        0&1\\
        -1&0
    \end{pmatrix},
    \label{eq:uncertainty}
\end{equation}
where $I_n$ denotes the $n\times n$ identity matrix.
The first moments can be set to zero because
the information quantities considered below
are invariant under local displacements.

Let $Z_2=\diag(1,-1)$.
The corresponding symplectic matrix of each
horizon transformation is
\begin{equation}
    S_h=
    \begin{pmatrix}
        \sqrt{G_h}I_2 & \sqrt{G_h-1}Z_2\\
        \sqrt{G_h-1}Z_2 & \sqrt{G_h}I_2
    \end{pmatrix}.
    \label{eq:pair_symplectic}
\end{equation}
In the mode order $(A,B,C,E_b,E_c)$,
the input covariance matrix is
\begin{equation}
    \sigma_0
    =
    \sigma_{ABC}^{(0)}\oplus I_2\oplus I_2.
    \label{eq:input_covariance}
\end{equation}
Let $\Pi$ denote the quadrature permutation from
$(A,B,C,E_b,E_c)$ to $(A,B,E_b,C,E_c)$,
and let $S=I_2\oplus S_b\oplus S_c$.
The output covariance matrix is
\begin{equation}
    \sigma_{\mathrm{out}}
    =S\Pi\sigma_0\Pi^TS^T,
    \label{eq:full_covariance}
\end{equation}
with the output mode order
$(A,B_{\mathrm I},B_{\mathrm{II}},
C_{\mathrm I},C_{\mathrm{II}})$.
The symplectic transformation preserves the input
purity, giving $\det\sigma_{\mathrm{out}}=1$.

Selecting the principal submatrix corresponding
to $A$, $B_{\mathrm I}$, and $C_{\mathrm I}$ gives
\begin{equation}
    \sigma_{AB_{\mathrm I}C_{\mathrm I}}
    =X\sigma_{ABC}^{(0)}X^T+Y,
    \label{eq:XY}
\end{equation}
where
\begin{align}
    X&=I_2\oplus\sqrt{G_b}I_2
    \oplus\sqrt{G_c}I_2,
    \nonumber\\
    Y&=0_2\oplus(G_b-1)I_2
    \oplus(G_c-1)I_2,
    \label{eq:XY_matrices}
\end{align}
and $0_2$ denotes the $2\times2$ zero matrix.

Each retained mode thus undergoes a quantum-limited
Gaussian amplifier channel
\cite{Weedbrook2012,BradlerAdami2015,
CarusoGiovannettiHolevo2006}.
Both quadratures are amplified by $\sqrt{G_h}$,
while the vacuum auxiliary contributes the minimum
added noise $(G_h-1)I_2$.
Although $Y$ contains no correlations between the two
channels, the initial covariance block $V_{BC}$
between $B$ and $C$ becomes $\sqrt{G_bG_c}\,V_{BC}$.

At fixed geometry, $G_h\to1$ as $\omega_h/T_h\to\infty$,
and the corresponding retained channel approaches
the identity.
The geometric limits and their dependence on frequency
normalization are discussed in
Appendix~\ref{app:vacuum_limits}.

For a given input covariance matrix, the gains
$G_b$ and $G_c$ determine the correlations in the
four tripartite reductions involving the reference
and one output from each horizon.

\section{Gaussian states and tripartite interaction information}
\label{sec:gaussian_states}

\subsection{Symmetric Gaussian input and tripartite reductions}
\label{subsec:input_state}
\label{subsec:reductions}

We consider a fully symmetric pure three-mode Gaussian
state in its standard form~\cite{Adesso2006}, with the
squeezing parametrization of
Refs.~\cite{Wu2025PLB,Ma2026}.
In the quadrature order $(x_A,p_A,x_B,p_B,x_C,p_C)$,
its covariance matrix is
\begin{equation}
    \sigma_{ABC}^{(0)}(s)
    =
    \begin{pmatrix}
        b_0I_2 & Z & Z\\
        Z & b_0I_2 & Z\\
        Z & Z & b_0I_2
    \end{pmatrix},
    \qquad
    Z=\diag(z_1,z_2),
    \label{eq:explicit_initial_covariance}
\end{equation}
where $s\geq0$ is the squeezing parameter and
\begin{align}
    b_0(s)
    &=\frac{\sqrt{4\cosh(4s)+5}}{3},
    \nonumber\\
    z_1(s)
    &=
    \frac{2\sinh^2(2s)+3\sinh(4s)}
    {3\sqrt{4\cosh(4s)+5}},
    \nonumber\\
    z_2(s)
    &=
    \frac{2\sinh^2(2s)-3\sinh(4s)}
    {3\sqrt{4\cosh(4s)+5}}.
    \label{eq:initial_parameters}
\end{align}
Here $b_0$ is the local quadrature variance,
while $z_1$ and $z_2$ characterize correlations
between different modes.

In the quadrature order with all positions preceding
the momenta, the position and momentum covariance
blocks are positive definite and simultaneously
diagonalizable.
Their eigenvalues satisfy
\begin{align}
    (b_0+2z_1)(b_0+2z_2)&=1,
    \nonumber\\
    (b_0-z_1)(b_0-z_2)&=1.
    \label{eq:initial_purity_identities}
\end{align}
Thus, all three symplectic eigenvalues are equal
to one.
An explicit construction of the covariance matrix
is given in Appendix~\ref{app:preparation}.

The state is invariant under any permutation
of the three modes, including $B\leftrightarrow C$.
The standard form in Eq.~\eqref{eq:explicit_initial_covariance}
is specified in the quadrature basis on which
the amplifier channels act, without additional
local squeezing before amplification.
At $s=0$, we have $b_0=1$ and $z_1=z_2=0$,
corresponding to a product of three vacuum states.

Applying Eq.~\eqref{eq:full_covariance} to
$\sigma_{ABC}^{(0)}$ gives the five-mode output
covariance matrix.
For each horizon $h\in\{b,c\}$, we introduce
\begin{align}
    g_{h,\mathrm I}
    &=\sqrt{G_h},
    \qquad
    g_{h,\mathrm{II}}=\sqrt{G_h-1},
    \nonumber\\
    \nu_{h,\mathrm I}
    &=(b_0+1)G_h-1,
    \nonumber\\
    \nu_{h,\mathrm{II}}
    &=(b_0+1)G_h-b_0,
    \label{eq:output_block_parameters}
\end{align}
where $g_{h,\alpha}$ is the magnitude of the
signal transformation coefficient and
$\nu_{h,\alpha}$ is the local quadrature variance
of output $\alpha$.
The complete five-mode covariance matrix is given
in Appendix~\ref{app:full_cov}.

Let $\alpha,\beta\in\{\mathrm I,\mathrm{II}\}$
label the outputs selected from the black hole
and cosmological horizons, respectively.
We define
$\mathcal P_{\mathrm I}=I_2$,
$\mathcal P_{\mathrm{II}}=Z_2$, and
\begin{equation}
    L_{h,\alpha}
    =g_{h,\alpha}\mathcal P_\alpha.
    \label{eq:sector_coefficients}
\end{equation}
The covariance blocks of the selected modes are
\begin{align}
    V_{h,\alpha}
    &=\nu_{h,\alpha}I_2,
    \nonumber\\
    D_{h,\alpha}
    &=ZL_{h,\alpha}^{T},
    \nonumber\\
    K_{\alpha\beta}
    &=L_{b,\alpha}ZL_{c,\beta}^{T}.
    \label{eq:reduction_blocks}
\end{align}
Here $V_{h,\alpha}$ is the local covariance
matrix, $D_{h,\alpha}$ describes correlations
between the reference and a horizon output,
and $K_{\alpha\beta}$ describes correlations
between outputs from different horizons.

The reduced covariance matrix for
$(A,B_\alpha,C_\beta)$ is
\begin{equation}
    \sigma_{AB_\alpha C_\beta}
    =
    \begin{pmatrix}
        b_0I_2 & D_{b,\alpha} & D_{c,\beta}\\
        D_{b,\alpha}^{T}
        & V_{b,\alpha} & K_{\alpha\beta}\\
        D_{c,\beta}^{T}
        & K_{\alpha\beta}^{T} & V_{c,\beta}
    \end{pmatrix}.
    \label{eq:unified_reduction}
\end{equation}
Since $Z$ and $Z_2$ commute,
\begin{equation}
    \widetilde Z\equiv ZZ_2=Z_2Z
    =\diag(z_1,-z_2),
    \qquad Z_2ZZ_2=Z.
    \label{eq:simplified_correlation_block}
\end{equation}
It follows that
\begin{equation}
    K_{\alpha\beta}
    =
    g_{b,\alpha}g_{c,\beta}
    \begin{cases}
        Z, & \alpha=\beta,\\
        \widetilde Z, & \alpha\ne\beta.
    \end{cases}
    \label{eq:sector_cross_block}
\end{equation}
Equation~\eqref{eq:unified_reduction} describes
all four tripartite reductions.
Their one-mode and two-mode covariance matrices
are obtained by selecting the corresponding
principal submatrices.

\subsection{R\'enyi-2 interaction information}
\label{subsec:information_measures}

For a Gaussian state $\rho_X$ with covariance
matrix $\sigma_X$, the R\'enyi entropy of
order two is~\cite{Adesso2012}
\begin{equation}
    S_2(X)
    =-\ln\tr\rho_X^2
    =\frac{1}{2}\ln\det\sigma_X.
    \label{eq:renyi2_entropy}
\end{equation}
All logarithms are natural, and the information
quantities are expressed in nats.
For Gaussian states, $S_2$ satisfies strong
subadditivity~\cite{Adesso2012,AdessoSimon2016}.

We define the R\'enyi-2 mutual information as
\begin{equation}
    I_2(X:Y)
    =S_2(X)+S_2(Y)-S_2(XY).
    \label{eq:renyi2_mutual_information}
\end{equation}
Using the entropy formulation of interaction
information~\cite{McGill1954}, we introduce
\begin{align}
    I_3^{(2)}(X:Y:W)
    &=I_2(X:Y)+I_2(X:W)-I_2(X:YW)
    \nonumber\\
    &=S_2(X)+S_2(Y)+S_2(W)-S_2(XY)
    \nonumber\\
    &\quad-S_2(XW)-S_2(YW)+S_2(XYW).
    \label{eq:tripartite_information}
\end{align}

This quantity is symmetric under permutations
of its arguments.
A positive value indicates that the sum of the
two pairwise mutual informations exceeds the
mutual information between one subsystem and
the other two jointly, while a negative value
indicates the opposite relation.

For a pure tripartite state, the interaction
information vanishes by equality of complementary
entropies, even when the subsystems are entangled.
It also vanishes when one subsystem is in
a product state with the other two jointly.
The interaction information therefore does not
measure tripartite entanglement.
Separability requires distinct criteria
\cite{Giedke2001}.

For the four tripartite reductions, we define
\begin{equation}
    F_{\alpha\beta}
    \equiv I_3^{(2)}(A:B_\alpha:C_\beta),
    \qquad
    \alpha,\beta\in\{\mathrm I,\mathrm{II}\}.
    \label{eq:sector_measures}
\end{equation}
Only $F_{\mathrm{I,I}}$ involves both locally
accessible horizon outputs.

Using Eqs.~\eqref{eq:renyi2_entropy}
and~\eqref{eq:tripartite_information}, we obtain
\begin{equation}
    F_{\alpha\beta}
    =
    \frac{1}{2}\ln
    \frac{
        \det\sigma_A
        \det\sigma_{B_\alpha}
        \det\sigma_{C_\beta}
        \det\sigma_{AB_\alpha C_\beta}
    }{
        \det\sigma_{AB_\alpha}
        \det\sigma_{AC_\beta}
        \det\sigma_{B_\alpha C_\beta}
    }.
    \label{eq:F_determinant_form}
\end{equation}
The single-mode determinants are
$\det\sigma_A=b_0^2$,
$\det\sigma_{B_\alpha}=\nu_{b,\alpha}^2$,
and $\det\sigma_{C_\beta}=\nu_{c,\beta}^2$.

Let $h_\alpha$ denote $B_\alpha$ for $h=b$
and $C_\alpha$ for $h=c$.
For the input specified in
Eq.~\eqref{eq:explicit_initial_covariance},
the determinant of $\sigma_{Ah_\alpha}$
is independent of the output index $\alpha$:
\begin{align}
    \Gamma_{Ah}
    &\equiv\det\sigma_{Ah_\alpha}
    =b_0^2+\Theta_sG_h(G_h-1),
    \nonumber\\
    \Theta_s
    &=\frac{(b_0+1)^3(3b_0-1)}{4b_0}.
    \label{eq:reference_signal_det}
\end{align}
Thus, the reductions $Ah_{\mathrm I}$ and
$Ah_{\mathrm{II}}$ have equal R\'enyi-2 entropies.

For outputs from different horizons,
\begin{align}
    \Gamma_{\alpha\beta}
    &\equiv\det\sigma_{B_\alpha C_\beta}
    \nonumber\\
    &=
    \prod_{k=1}^{2}
    \left(
        \nu_{b,\alpha}\nu_{c,\beta}
        -g_{b,\alpha}^2g_{c,\beta}^2z_k^2
    \right).
    \label{eq:signal_signal_det}
\end{align}
Since the global five-mode state is pure,
the complementary subsystems
$AB_\alpha C_\beta$ and
$B_{\bar\alpha}C_{\bar\beta}$ have equal
R\'enyi-2 entropies.
It follows that
\begin{equation}
    \det\sigma_{AB_\alpha C_\beta}
    =\Gamma_{\bar\alpha\bar\beta},
    \label{eq:three_mode_det}
\end{equation}
where $\overline{\mathrm I}=\mathrm{II}$ and
$\overline{\mathrm{II}}=\mathrm I$.
The determinant calculations are detailed in
Appendix~\ref{app:determinants}.

Substitution into Eq.~\eqref{eq:F_determinant_form}
gives
\begin{align}
    F_{\alpha\beta}
    &=
    \ln\frac{
        b_0\nu_{b,\alpha}\nu_{c,\beta}
    }{
        \sqrt{\Gamma_{Ab}\Gamma_{Ac}}
    }
    +\frac{1}{2}\ln
    \frac{\Gamma_{\bar\alpha\bar\beta}}
         {\Gamma_{\alpha\beta}}.
    \label{eq:F_closed_form}
\end{align}
For the chosen input state, the four quantities
$F_{\alpha\beta}$ are determined by the squeezing
parameter $s$ and the gains $G_b$ and $G_c$.

\section{Nonadditivity of tripartite interaction information}
\label{sec:analytical_structure}

We first examine the dependence of the tripartite
interaction information on the independent gains
$G_b$ and $G_c$, without imposing the constraints
from the SdS geometry.

\subsection{Complementarity and nonadditivity}
\label{subsec:complementary_relations}
\label{subsec:joint_corrections}

Since the complete five-mode output is pure,
complementary subsystems have equal entropies.
It follows that
\begin{equation}
 I_2(A:B_\alpha C_\beta)
 +I_2(A:B_{\bar\alpha}C_{\bar\beta})
 =2S_2(A).
 \label{eq:J_complementarity}
\end{equation}
Using the definition of tripartite interaction
information, we obtain
\begin{align}
 F_{\alpha\beta}+F_{\bar\alpha\bar\beta}
 &=\sum_{h=b,c}\sum_{\zeta=\mathrm I,\mathrm{II}}
 I_2(A:h_\zeta)-2S_2(A).
 \label{eq:complementary_expansion}
\end{align}

Define the contribution associated with each horizon by
\begin{equation}
 \Xi_h\equiv I_3^{(2)}
 (A:h_{\mathrm I}:h_{\mathrm{II}}),
 \qquad h=b,c.
 \label{eq:Xi_definition}
\end{equation}
Global purity also implies
\begin{equation}
 I_2(A:B_{\mathrm I}B_{\mathrm{II}})
 +I_2(A:C_{\mathrm I}C_{\mathrm{II}})
 =2S_2(A).
\end{equation}
Equation~\eqref{eq:complementary_expansion} therefore
reduces to
\begin{align}
 F_{\mathrm{I,I}}+F_{\mathrm{II,II}}
 &=F_{\mathrm{I,II}}+F_{\mathrm{II,I}}
 \nonumber\\
 &=\Xi_b+\Xi_c.
 \label{eq:sector_sum_rule}
\end{align}
This identity is a consequence of global purity and
does not require a Gaussian or permutation symmetric
input.

The local isometry preserves the mutual information
between $A$ and the complete output pair of each
amplifier. For the symmetric input considered here,
\begin{equation}
 I_2(A:B_{\mathrm I}B_{\mathrm{II}})
 =I_2(A:C_{\mathrm I}C_{\mathrm{II}})
 =\ln b_0.
\end{equation}
Using Eq.~\eqref{eq:reference_signal_det}, we find
\begin{align}
 \Xi_h
 &=\ln\frac{b_0\nu_{h,\mathrm I}\nu_{h,\mathrm{II}}}
 {\Gamma_{Ah}}
 \nonumber\\
 &=\ln\left[
 1+\frac{(b_0+1)^2(b_0-1)^2G_h(G_h-1)}
 {4b_0\Gamma_{Ah}}
 \right].
 \label{eq:Xi_closed_form}
\end{align}
Each contribution thus depends only on the
corresponding gain and the initial squeezing.

When $G_c=1$, the cosmological partner is an
independent vacuum mode, so that
\begin{align}
 F_{\mathrm{I,I}}=F_{\mathrm{II,I}}&=\Xi_b,
 \nonumber\\
 F_{\mathrm{I,II}}=F_{\mathrm{II,II}}&=0.
 \label{eq:single_channel_b}
\end{align}
Similarly, when $G_b=1$,
\begin{align}
 F_{\mathrm{I,I}}=F_{\mathrm{I,II}}&=\Xi_c,
 \nonumber\\
 F_{\mathrm{II,I}}=F_{\mathrm{II,II}}&=0.
 \label{eq:single_channel_c}
\end{align}
These limits provide reference values for quantifying
the deviations from additivity when both amplifiers
act on the initial state. We define
\begin{align}
 \mathcal K_{\rm same}
 &\equiv\Xi_b+\Xi_c-F_{\mathrm{I,I}}
 =F_{\mathrm{II,II}},
 \nonumber\\
 \mathcal K_{\rm mix}
 &\equiv F_{\mathrm{I,II}}-\Xi_c.
 \label{eq:joint_corrections_definition}
\end{align}
The four interaction informations can then be
expressed as
\begin{align}
 F_{\mathrm{I,I}}
 &=\Xi_b+\Xi_c-\mathcal K_{\rm same},
 \nonumber\\
 F_{\mathrm{II,II}}
 &=\mathcal K_{\rm same},
 \nonumber\\
 F_{\mathrm{I,II}}
 &=\Xi_c+\mathcal K_{\rm mix},
 \nonumber\\
 F_{\mathrm{II,I}}
 &=\Xi_b-\mathcal K_{\rm mix}.
 \label{eq:joint_residuals}
\end{align}
Both corrections vanish when either gain is unity.
The deviations arise from the dependence of the
interaction information on the two gains, rather
than from a coupling between the amplifiers.

The permutation symmetry of the input further gives
\begin{equation}
 F_{\alpha\beta}(G_b,G_c)
 =F_{\beta\alpha}(G_c,G_b).
 \label{eq:gain_exchange}
\end{equation}
Accordingly, $\mathcal K_{\rm same}$ is symmetric
under exchange of the gains, whereas
$\mathcal K_{\rm mix}$ is antisymmetric and
vanishes at equal gains.

Let $R(G_b,G_c)=F_{\mathrm{I,I}}(G_b,G_c)$.
For a fixed input covariance matrix,
Eqs.~\eqref{eq:sector_sum_rule}--%
\eqref{eq:single_channel_c} imply
\begin{align}
 F_{\mathrm{II,II}}(G_b,G_c)
 &=R(G_b,1)+R(1,G_c)
 \nonumber\\
 &\quad-R(G_b,G_c),
 \label{eq:retained_reconstruction}
\end{align}
where $R(1,1)=0$ follows from the purity of the input.
Under the channel model considered here, the
interaction information involving both partner modes
can therefore be inferred from three preparations
of the retained state, provided that the input
covariance matrix is identical in all three settings.

The retained interaction information also characterizes
the difference between the losses of joint and
individual mutual information. Define
\begin{align}
 L_B&=I_2(A:B)-I_2(A:B_{\mathrm I}),\nonumber\\
 L_C&=I_2(A:C)-I_2(A:C_{\mathrm I}),\nonumber\\
 L_{BC}&=I_2(A:BC)
       -I_2(A:B_{\mathrm I}C_{\mathrm I}),
\end{align}
where the first and second terms refer to the input
and output states, respectively. Since
$I_3^{(2)}(A:B:C)=0$, we obtain
\begin{equation}
 F_{\mathrm{I,I}}=L_{BC}-L_B-L_C.
 \label{eq:loss_balance}
\end{equation}
Unlike Eq.~\eqref{eq:retained_reconstruction},
this relation compares the mutual informations
before and after amplification at a single pair of
gains.

\subsection{Positivity and monotonicity}
\label{subsec:response_kernel}

For $s>0$ and $G_h>1$,
Eq.~\eqref{eq:Xi_closed_form} gives $\Xi_h>0$.
At fixed $s>0$, $\Xi_h$ increases strictly with
$G_h$ and approaches the finite limit
\begin{equation}
 \lim_{G_h\to\infty}\Xi_h
 =\ln\frac{4b_0^2}{(b_0+1)(3b_0-1)}.
 \label{eq:Xi_saturation_main}
\end{equation}
The derivative is given in
Appendix~\ref{app:determinants}.
The contribution vanishes when $s=0$ or $G_h=1$.

To determine the signs of the joint corrections,
let $\mathcal F(x,y)$ denote the tripartite
interaction information of the Gaussian covariance
matrix
\begin{equation}
 \sigma_{ABC}^{(0)}(s)
 +\left(0_2\oplus xI_2\oplus yI_2\right),
 \qquad x,y\geq0,
 \label{eq:noise_covariance}
\end{equation}
where $x$ and $y$ are noise variances in units of
the vacuum variance. The dependence on the fixed
squeezing $s$ is left implicit.

The determinant ratio in
Eq.~\eqref{eq:F_determinant_form} is invariant
under invertible local congruence transformations.
Removing the local signal factors from
Eq.~\eqref{eq:unified_reduction} gives the effective
noise variances
\begin{equation}
 q_h=\frac{G_h-1}{G_h}
 \quad\text{and}\quad q_h^{-1}
\end{equation}
for the retained output and its partner, respectively.
Hence
\begin{align}
 F_{\mathrm{I,I}}
 &=\mathcal F(q_b,q_c),\nonumber\\
 F_{\mathrm{I,II}}
 &=\mathcal F(q_b,q_c^{-1}),\nonumber\\
 F_{\mathrm{II,I}}
 &=\mathcal F(q_b^{-1},q_c),\nonumber\\
 F_{\mathrm{II,II}}
 &=\mathcal F(q_b^{-1},q_c^{-1}).
 \label{eq:noise_sectors}
\end{align}
When either gain is unity, these expressions
are understood by continuity. The congruence
transformations are used only to evaluate the
determinant ratios and need not represent
physical quantum channels.

The mixed partial derivative
$\mathcal F_{xy}=\partial_x\partial_y\mathcal F$
can be written as
\begin{align}
 \mathcal F_{xy}(x,y)
 &=\frac12\sum_{k=1}^{2}z_k^2
 \left\{
 \frac{1}{[\Delta_k+b_0(x+y)+xy]^2}
 \right.
 \nonumber\\
 &\qquad\left.
 -\frac{1}{[1+b_0(x+y)+\Delta_kxy]^2}
 \right\},
 \label{eq:noise_derivative_main}
\end{align}
where $\Delta_k=b_0^2-z_k^2$.
For the initial covariance matrix in
Eq.~\eqref{eq:explicit_initial_covariance},
$\Delta_k>1$ and $z_k\neq0$ for $s>0$.
The two positive terms inside the square brackets
in the denominators differ by
$(\Delta_k-1)(1-xy)$. Therefore,
\begin{equation}
 \operatorname{sgn}\mathcal F_{xy}(x,y)
 =\operatorname{sgn}(xy-1),
 \qquad s>0.
 \label{eq:kernel_sign}
\end{equation}
The derivation of
Eq.~\eqref{eq:noise_derivative_main} is given in
Appendix~\ref{app:joint_signs}.

Using $\mathcal F(0,0)=0$ and
Eq.~\eqref{eq:retained_reconstruction}, we obtain
\begin{equation}
 \mathcal K_{\rm same}
 =-\int_0^{q_b}dx\int_0^{q_c}dy\,
 \mathcal F_{xy}(x,y).
 \label{eq:joint_same_sign}
\end{equation}
For finite gains above unity, $0<q_b,q_c<1$,
so that $\mathcal F_{xy}<0$ throughout the
integration region. Since $q_h$ increases
strictly with $G_h$, it follows that
\begin{equation}
 \mathcal K_{\rm same}>0,
 \qquad
 \frac{\partial\mathcal K_{\rm same}}
 {\partial G_h}>0,
 \quad h=b,c,
 \label{eq:same_monotonicity}
\end{equation}
for $s>0$ and $G_b,G_c>1$.
Thus the retained interaction information satisfies
\begin{equation}
 F_{\mathrm{I,I}}<\Xi_b+\Xi_c,
 \label{eq:retained_subadditivity}
\end{equation}
with the difference given exactly by
$F_{\mathrm{II,II}}$.

To determine the sign of $\mathcal K_{\rm mix}$,
note that $\partial_x\mathcal F(x,y)$ vanishes
as $y\to\infty$ at fixed $x$, as follows from
Eq.~\eqref{eq:noise_log}. Hence
\begin{equation}
 \partial_x\mathcal F(x,y)
 =-\int_y^\infty dv\,\mathcal F_{xy}(x,v)<0
 \quad (xy\geq1).
 \label{eq:kernel_decreasing}
\end{equation}
For $G_b\geq G_c>1$, we have $q_b/q_c\geq1$.
It follows that
$F_{\mathrm{I,II}}=\mathcal F(q_b,q_c^{-1})$
decreases strictly with $G_b$ at fixed $G_c$ in
this region. Since $\mathcal K_{\rm mix}$ vanishes
at equal gains and is antisymmetric under gain
exchange, we obtain
\begin{equation}
 \operatorname{sgn}\mathcal K_{\rm mix}
 =\operatorname{sgn}(G_c-G_b),
 \label{eq:joint_mix_sign}
\end{equation}
for $s>0$ and $G_b,G_c>1$.

\begin{figure*}[!tp]
 \centering
 \begin{minipage}[t]{0.45\textwidth}
 \centering
 \sdsfigure[width=\linewidth]{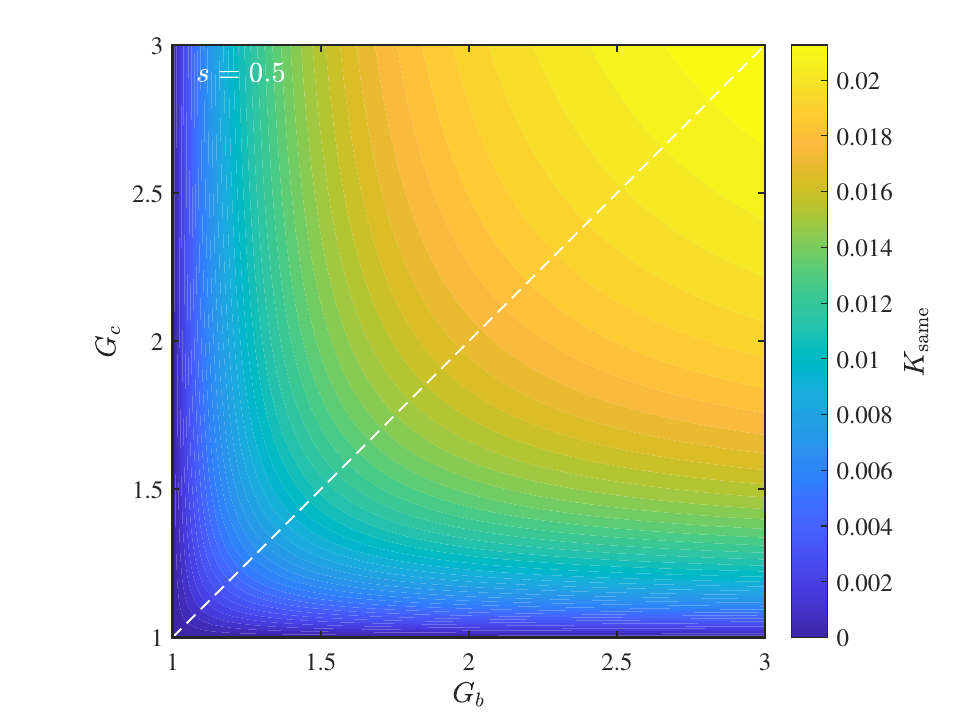}
 \par (a)
 \end{minipage}\hfill
 \begin{minipage}[t]{0.45\textwidth}
 \centering
 \sdsfigure[width=\linewidth]{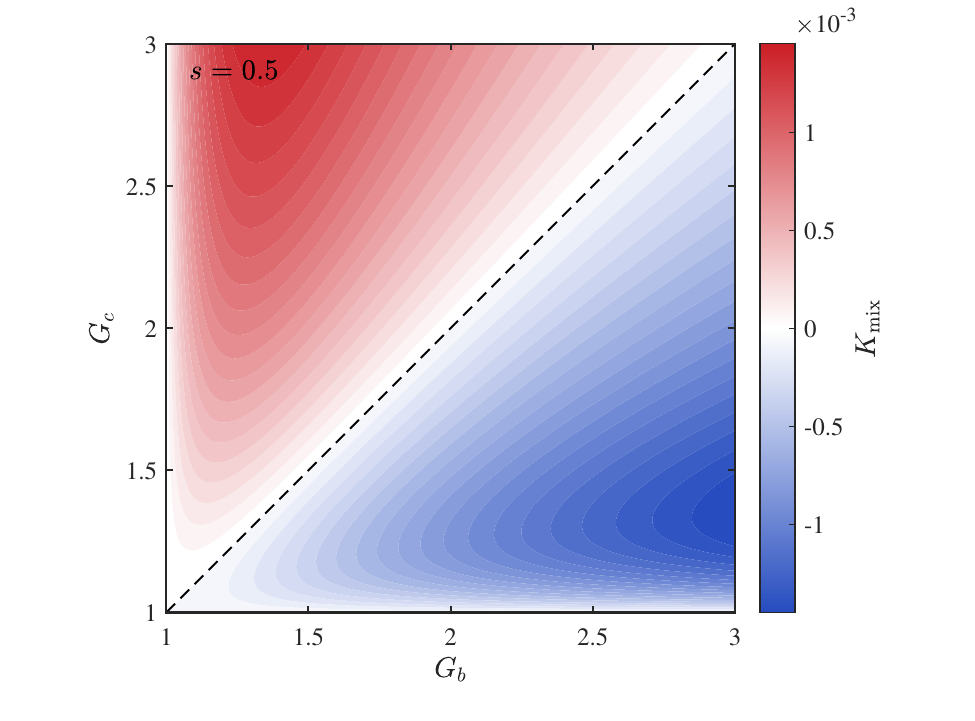}
 \par (b)
 \end{minipage}
 \caption{Joint corrections as functions of
 $G_b$ and $G_c$ at $s=0.5$:
 (a) $\mathcal K_{\rm same}=F_{\mathrm{II,II}}$;
 (b) $\mathcal K_{\rm mix}=F_{\mathrm{I,II}}-\Xi_c$.
 The dashed lines indicate equal gains.}
 \label{fig:gain_joint_corrections}
\end{figure*}

Figure~\ref{fig:gain_joint_corrections} illustrates
these results for $1\leq G_b,G_c\leq3$.
The correction $\mathcal K_{\rm same}$ is
nonnegative and symmetric, whereas
$\mathcal K_{\rm mix}$ changes sign across
the equal gain line.

\subsection{Ordering of tripartite interaction information}
\label{subsec:information_redistribution}

The difference between the interaction informations
of the two mixed reductions is
\begin{align}
 \Delta_{\rm mix}
 &\equiv F_{\mathrm{I,II}}-F_{\mathrm{II,I}}
 \nonumber\\
 &=\Xi_c-\Xi_b+2\mathcal K_{\rm mix}.
 \label{eq:mixed_difference}
\end{align}
For $s>0$, the strict monotonicity of $\Xi_h$ and
Eq.~\eqref{eq:joint_mix_sign} give
\begin{equation}
 \operatorname{sgn}\Delta_{\rm mix}
 =\operatorname{sgn}(G_c-G_b).
 \label{eq:mixed_order_exact}
\end{equation}
This relation holds for all finite $G_b,G_c\geq1$,
including the boundaries where one amplifier has
unit gain.

To establish the ordering of all four values,
consider $1<G_c\leq G_b<\infty$.
For $q_b\leq x\leq q_b^{-1}$ and $y=q_c^{-1}$,
the condition $xy\geq1$ holds. Equation~%
\eqref{eq:kernel_decreasing} therefore yields
\begin{align}
 F_{\mathrm{I,II}}-F_{\mathrm{II,II}}
 &=-\int_{q_b}^{q_b^{-1}}
 \partial_x\mathcal F(x,q_c^{-1})\,dx
 \nonumber\\
 &>0.
 \label{eq:sector_gap}
\end{align}
By Eq.~\eqref{eq:sector_sum_rule}, this difference
also equals $F_{\mathrm{I,I}}-F_{\mathrm{II,I}}$.
Combining these relations with
Eqs.~\eqref{eq:same_monotonicity} and
\eqref{eq:mixed_order_exact}, we arrive at
\begin{equation}
 \begin{aligned}
 F_{\mathrm{I,I}}
 &>F_{\mathrm{II,I}}
 \geq F_{\mathrm{I,II}}\\
 &>F_{\mathrm{II,II}}>0
 \end{aligned}
 \label{eq:all_gain_order}
\end{equation}
for $s>0$ and $1<G_c\leq G_b<\infty$.
Equality between the two mixed values occurs
only at $G_b=G_c$. Interchanging the gains
reverses their ordering.

Thus all four interaction informations are
strictly positive for nonzero initial squeezing
and finite gains above unity. If either gain is
unity, the values reduce to
Eqs.~\eqref{eq:single_channel_b} and
\eqref{eq:single_channel_c}. For $s=0$, all
four values vanish.

In nondegenerate SdS spacetime, $T_b>T_c$ implies
$G_b>G_c$ at a common finite positive Killing
frequency. All inequalities in
Eq.~\eqref{eq:all_gain_order} are then strict.

\subsection{Expansion near unit gain}
\label{subsec:weak_gain_expansion}

The relative magnitudes of the individual contributions
and joint corrections become explicit near unit gain.
Let
\begin{equation}
 \delta_h=G_h-1,
 \qquad
 \delta_+=\delta_b+\delta_c.
\end{equation}
Expanding Eq.~\eqref{eq:Xi_closed_form} at fixed $s$
gives
\begin{equation}
 \Xi_h=A_s\delta_h+O(\delta_h^2),
 \qquad
 A_s=\frac{(b_0^2-1)^2}{4b_0^3}.
 \label{eq:weak_gain_Xi}
\end{equation}
The corresponding expansions of the joint corrections
as $\delta_+\to0$ are
\begin{align}
 \mathcal K_{\rm same}
 &=c(s)\delta_b\delta_c
 +O(\delta_b\delta_c\delta_+),
 \nonumber\\
 \mathcal K_{\rm mix}
 &=d(s)\delta_b\delta_c(\delta_c-\delta_b)
 \nonumber\\
 &\quad+O\bigl(
 \delta_b\delta_c|\delta_c-\delta_b|\delta_+
 \bigr),
 \label{eq:weak_gain_main}
\end{align}
where
\begin{align}
 c(s)&=
 \frac{(b_0^2-1)^2(11b_0^4+6b_0^2-1)}
 {32b_0^6},
 \label{eq:coefficient_c_main}\\
 d(s)&=
 \frac{(b_0^2-1)^2(3b_0^4+6b_0^2-1)}
 {32b_0^7}.
 \label{eq:coefficient_d_main}
\end{align}
All three coefficients are positive for $s>0$.
The derivation of Eq.~\eqref{eq:weak_gain_main}
is given in Appendix~\ref{app:small_gain}.

The individual contributions appear at first order
in the gain increments, whereas the nonadditivity
of the retained interaction information appears at
second order. The correction to the mixed reductions
first appears at third order and is further suppressed
near equal gains by the factor $\delta_c-\delta_b$.

The positivity of the leading coefficient $c(s)$
depends on the structure of the input covariance
matrix in the quadrature basis of the amplifiers.
As shown in Appendix~\ref{app:small_gain}, identical
local squeezing operations before amplification can
reverse its sign while preserving the purity and
permutation symmetry of the input.

Purity and permutation symmetry alone are therefore
insufficient to establish the positivity and ordering
relations derived in this section.

\section{Geometric dependence and frequency control}
\label{sec:results}
\label{sec:peak_and_control}

The SdS geometry determines the gains of the two
amplifiers and hence the tripartite interaction
information. Unless otherwise stated, the numerical
results are obtained using the reference parameters
\begin{equation}
 \begin{aligned}
 M/M_0&=1, &\Lambda M_0^2&=0.05,\\
 \omega_bM_0=\omega_cM_0&=0.05, &s&=0.5,
 \end{aligned}
 \label{eq:reference_parameters}
\end{equation}
where $M_0$ is a fixed mass unit.
The corresponding gain increments are
$G_b-1\simeq0.20191$ and $G_c-1\simeq0.02319$.
Throughout this section, we consider nondegenerate
SdS geometries.

\subsection{Geometric dependence of horizon gains}
\label{subsec:mass}
\label{subsec:cosmological_constant}

At fixed $\Lambda$, differentiation of the horizon
equation gives
\begin{equation}
 \frac{dr_h}{dM}=\frac{2}{r_hf'(r_h)}.
\end{equation}
As $M$ increases, the black hole horizon expands
and the cosmological horizon contracts.
Both surface gravities decrease, leading to
smaller gains at fixed positive Killing frequencies.

\begin{figure*}[!tp]
 \centering
 \begin{minipage}[t]{0.48\textwidth}
 \centering
 \sdsfigure[width=\linewidth]{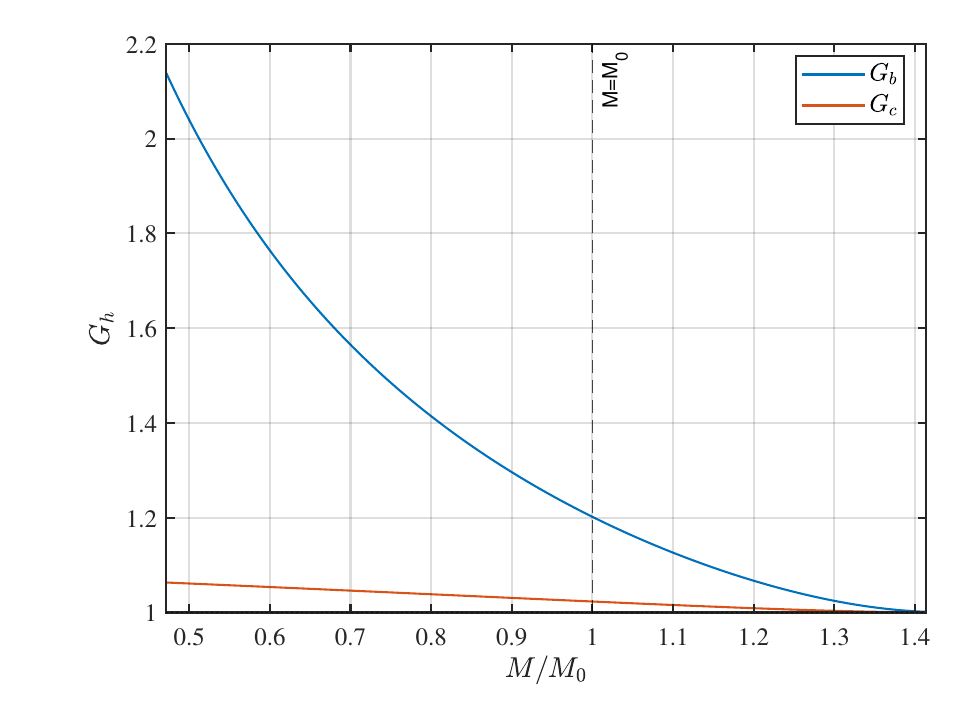}
 \par (a)
 \end{minipage}\hfill
 \begin{minipage}[t]{0.48\textwidth}
 \centering
 \sdsfigure[width=\linewidth]{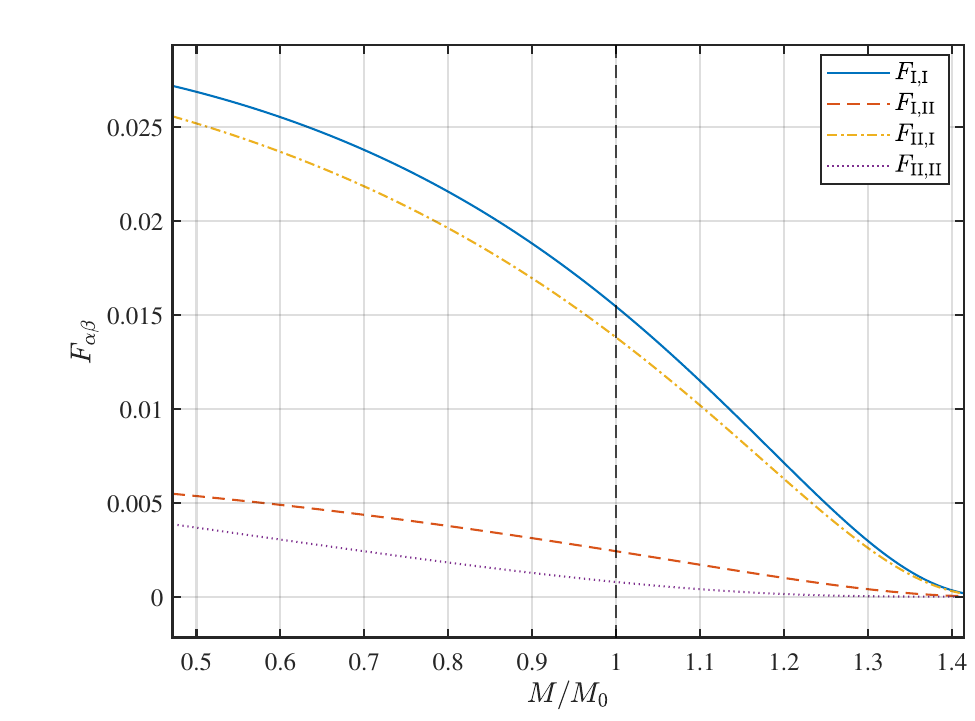}
 \par (b)
 \end{minipage}
 \caption{Dependence on the mass $M$ at fixed
 $\Lambda M_0^2=0.05$:
 (a) horizon gains;
 (b) tripartite interaction information.
 Here $s=0.5$ and
 $\omega_bM_0=\omega_cM_0=0.05$.}
 \label{fig:mass_tripartite_MI}
\end{figure*}

Figure~\ref{fig:mass_tripartite_MI} shows that
all four values of interaction information
decrease over the sampled mass interval
$0.4714\leq M/M_0\leq1.4142$.
Their ordering follows from
Eq.~\eqref{eq:all_gain_order}, since $G_b>G_c$
at a common positive frequency.

We next fix $M=M_0$ and vary the dimensionless
cosmological constant
\begin{equation}
 \lambda\equiv\Lambda M_0^2,
 \qquad 0<\lambda<\frac19.
\end{equation}
Although both scans vary $9M^2\Lambda$, they
differ in their frequency dependence. At fixed
Killing frequencies, the dimensionless frequencies
$M\omega_h$ vary with the mass but remain constant
when only the cosmological constant changes.

The horizon equation gives
\begin{equation}
 \kappa_b=\frac{3M_0-r_b}{r_b^2},
 \qquad
 \kappa_c=\frac{r_c-3M_0}{r_c^2}.
 \label{eq:lambda_surface_gravities}
\end{equation}
As $\lambda$ increases, $r_b$ increases from
$2M_0$ toward $3M_0$, whereas $r_c$ decreases
from infinity toward $3M_0$.
The black hole surface gravity therefore
decreases monotonically. In contrast,
\begin{equation}
 \frac{d\kappa_c}{dr_c}
 =\frac{6M_0-r_c}{r_c^3},
 \label{eq:lambda_kappa_c_derivative}
\end{equation}
which vanishes at $r_c=6M_0$.
The cosmological temperature attains its unique
maximum at
\begin{align}
 \lambda_0&=\frac1{18},\nonumber\\
 \kappa_c^{\max}M_0&=\frac1{12},
 \qquad
 T_c^{\max}M_0=\frac1{24\pi}.
 \label{eq:lambda_thermodynamic_peak}
\end{align}

At fixed positive frequency,
\begin{equation}
 \frac{\partial G_h}{\partial T_h}
 =\frac{\omega_h}{T_h^2}G_h(G_h-1)>0.
\end{equation}
Thus $G_c$ attains its maximum at $\lambda_0$,
whereas $G_b$ decreases monotonically throughout
the nondegenerate interval.
Equation~\eqref{eq:lambda_thermodynamic_peak}
also gives
\begin{equation}
 G_c-1\leq
 \frac{1}{\exp(24\pi\omega_cM_0)-1}.
 \label{eq:cosmological_gain_bound}
\end{equation}
For $\omega_cM_0=0.05$ and $0.10$, the upper
bounds are approximately $2.36\times10^{-2}$
and $5.32\times10^{-4}$, respectively.
This rapid suppression motivates the reference
frequency in Eq.~\eqref{eq:reference_parameters}.

At the reference geometry, the chosen frequency
lies below the barrier scale
$M_0\sqrt{\max_r V_0(r)}\simeq0.0976$
of the $\ell=0$ effective potential.
The approximation near the horizons is restricted
to regions where $|V_\ell(r)|/\omega_h^2\ll1$.
The gains characterize the selected local horizon
modes rather than their propagation through the
entire static region.

\begin{figure*}[!tp]
 \centering
 \begin{minipage}[t]{0.48\textwidth}
 \centering
 \sdsfigure[width=\linewidth]{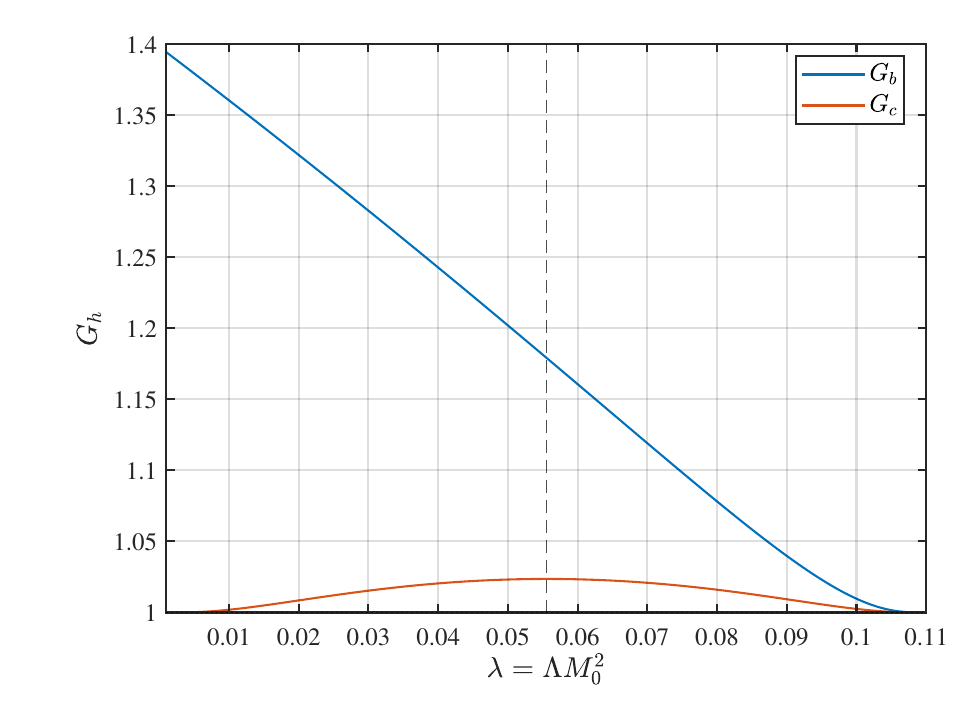}
 \par (a)
 \end{minipage}\hfill
 \begin{minipage}[t]{0.48\textwidth}
 \centering
 \sdsfigure[width=\linewidth]{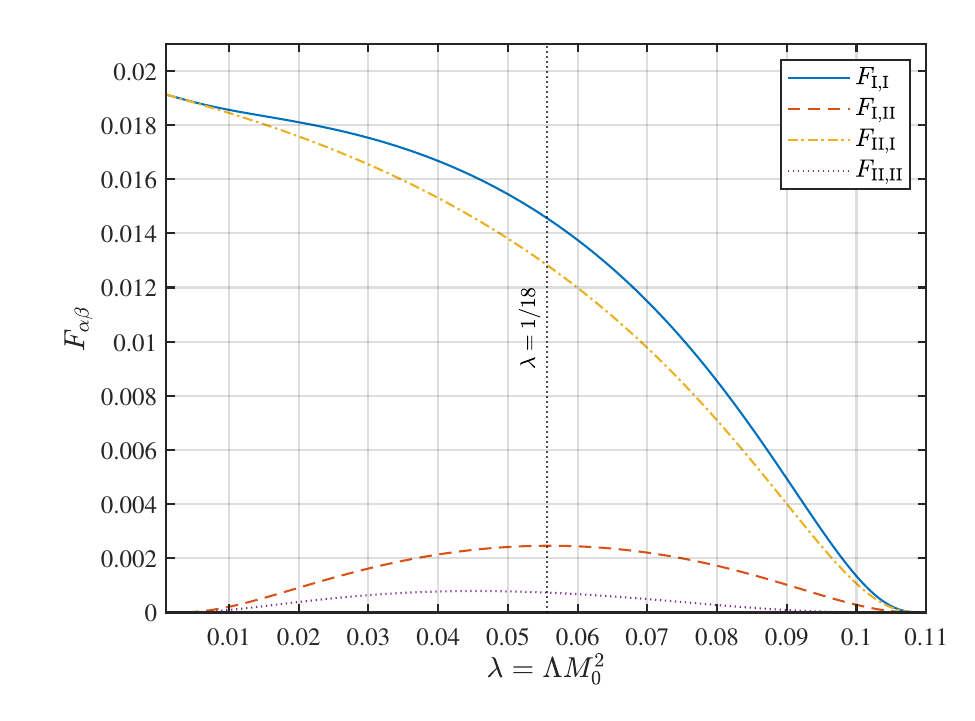}
 \par (b)
 \end{minipage}
 \caption{Dependence on
 $\lambda=\Lambda M_0^2$ at $M=M_0$:
 (a) horizon gains;
 (b) tripartite interaction information.
 The vertical dotted lines indicate
 $\lambda_0=1/18$, where the cosmological
 temperature and gain attain their maxima.
 Here $s=0.5$ and
 $\omega_bM_0=\omega_cM_0=0.05$.}
 \label{fig:lambda_tripartite_MI}
\end{figure*}

Figure~\ref{fig:lambda_tripartite_MI} shows
that $F_{\mathrm{I,I}}$ and $F_{\mathrm{II,I}}$
decrease over the sampled interval
$0.001\leq\lambda\leq0.11$, whereas
$F_{\mathrm{I,II}}$ and $F_{\mathrm{II,II}}$
exhibit nonmonotonic behavior.
Although the latter two reductions contain
the same cosmological partner $C_{\mathrm{II}}$,
their maxima occur at different values
of $\lambda$.

\subsection{Separation of information maxima}
\label{subsec:peak_shifts}

For fixed $M=M_0$, $s>0$, and
$\omega_b=\omega_c=\omega>0$, every global
maximizer of $F_{\mathrm{II,II}}$ lies below
$\lambda_0$, whereas every global maximizer
of $F_{\mathrm{I,II}}$ lies above it:
\begin{equation}
 0<\lambda_{\mathrm{II,II}}^{\max}
 <\lambda_0
 <\lambda_{\mathrm{I,II}}^{\max}<\frac19.
 \label{eq:peak_separation}
\end{equation}

Both information quantities are strictly positive
within the nondegenerate interval by
Eq.~\eqref{eq:all_gain_order}.
At fixed positive Killing frequency,
$G_c\to1$ as $\lambda\to0^+$, while
$G_b,G_c\to1$ as $\lambda\to1/9$.
The two quantities therefore vanish at both
endpoints and attain their global maxima
in the interior.

At a common positive frequency, $G_b>G_c>1$.
The results of Sec.~\ref{subsec:response_kernel}
give
\begin{equation}
 \frac{\partial F_{\mathrm{II,II}}}{\partial G_b}>0,
 \qquad
 \frac{\partial F_{\mathrm{I,II}}}{\partial G_b}<0.
\end{equation}
Since the cosmological gain is stationary
at $\lambda_0$, the total derivative of
either information quantity $F$ reduces to
\begin{equation}
 \left.\frac{dF}{d\lambda}\right|_{\lambda_0}
 =
 \left.
 \frac{\partial F}{\partial G_b}
 \frac{dG_b}{d\lambda}
 \right|_{\lambda_0}.
 \label{eq:peak_residual_derivatives}
\end{equation}
With $dG_b/d\lambda<0$, we obtain
\begin{equation}
 \left.
 \frac{dF_{\mathrm{II,II}}}{d\lambda}
 \right|_{\lambda_0}<0,
 \qquad
 \left.
 \frac{dF_{\mathrm{I,II}}}{d\lambda}
 \right|_{\lambda_0}>0.
 \label{eq:peak_derivative_signs}
\end{equation}

For $\lambda>\lambda_0$, both gains decrease
with $\lambda$. Since $F_{\mathrm{II,II}}$
increases strictly with either gain,
it decreases throughout this interval.

For any $\lambda<\lambda_0$, there exists
a unique point $\widetilde{\lambda}>\lambda_0$
with the same cosmological temperature.
The two points have equal $G_c$, but
$G_b(\widetilde{\lambda})<G_b(\lambda)$.
The strict decrease of $F_{\mathrm{I,II}}$
with $G_b$ at fixed $G_c$ therefore implies
\begin{equation}
 F_{\mathrm{I,II}}(\widetilde{\lambda})
 >F_{\mathrm{I,II}}(\lambda).
\end{equation}
Hence no point below $\lambda_0$ can be
a global maximizer of $F_{\mathrm{I,II}}$.
Together with
Eq.~\eqref{eq:peak_derivative_signs},
this establishes Eq.~\eqref{eq:peak_separation}.

At the reference parameters, numerical
maximization gives
\begin{align}
 \lambda_{\mathrm{I,II}}^{\max}
 &\simeq0.055947,\nonumber\\
 \lambda_{\mathrm{II,II}}^{\max}
 &\simeq0.045469.
 \label{eq:lambda_information_peaks}
\end{align}
The maximum of $F_{\mathrm{II,II}}$
lies approximately $18.2\%$ below $\lambda_0$,
whereas that of $F_{\mathrm{I,II}}$
lies only $0.7\%$ above it.

The small displacement of the latter maximum
can be estimated from
$F_{\mathrm{I,II}}=\Xi_c+\mathcal K_{\rm mix}$.
Since $\Xi_c$ attains a nondegenerate maximum
at $\lambda_0$, treating $\mathcal K_{\rm mix}$
as a perturbation gives
\begin{equation}
 \lambda_{\mathrm{I,II}}^{\max}-\lambda_0
 \simeq
 -\frac{\mathcal K_{\rm mix}'(\lambda_0)}
 {\Xi_c''(\lambda_0)},
 \label{eq:peak_shift_perturbative}
\end{equation}
where primes denote total derivatives with
respect to $\lambda$.
At the reference parameters, this estimate
gives $\lambda_{\mathrm{I,II}}^{\max}\simeq
0.055945$, in close agreement with
Eq.~\eqref{eq:lambda_information_peaks}.

\begin{figure*}[!tp]
 \centering
 \begin{minipage}[t]{0.48\textwidth}
 \centering
 \sdsfigure[width=\linewidth]
 {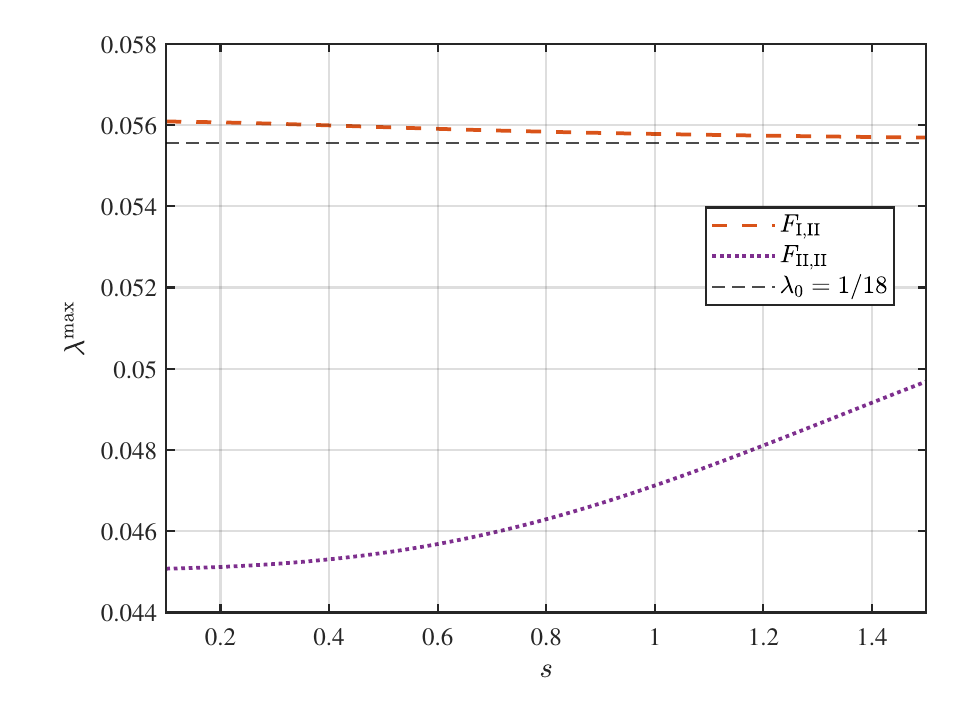}
 \par (a)
 \end{minipage}\hfill
 \begin{minipage}[t]{0.48\textwidth}
 \centering
 \sdsfigure[width=\linewidth]
 {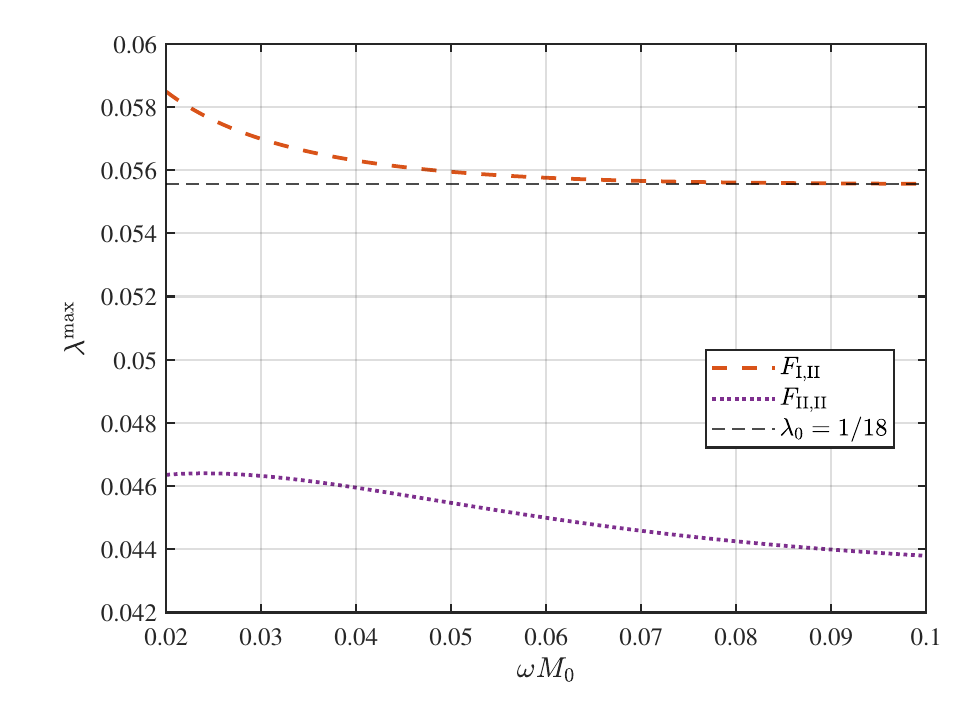}
 \par (b)
 \end{minipage}
 \caption{Locations of the maxima of
 $F_{\mathrm{I,II}}$ and $F_{\mathrm{II,II}}$
 at $M=M_0$:
 (a) varying $s$ at $\omega M_0=0.05$;
 (b) varying $\omega M_0$ at $s=0.5$.
 The dashed lines indicate $\lambda_0=1/18$.}
 \label{fig:peak_parameter_dependence}
\end{figure*}

Figure~\ref{fig:peak_parameter_dependence}
shows the dependence of the maximizing
locations on the initial squeezing and common
frequency, obtained by refining the sampled
maxima within $0.001\leq\lambda\leq0.11$.
Both maxima approach $\lambda_0$ as $s$
increases from $0.1$ to $1.5$.

Their frequency dependence is different.
As $\omega M_0$ increases from $0.02$ to
$0.10$, the displacement of
$F_{\mathrm{I,II}}$ decreases from
$2.93\times10^{-3}$ to
$1.23\times10^{-5}$.
The maximum of $F_{\mathrm{II,II}}$,
however, first moves slightly toward
$\lambda_0$ and subsequently moves away
from it. Their distinct limiting behavior
at high frequencies can be understood from
the different roles of the two horizon
temperatures.

\subsection{High-frequency asymptotics}
\label{subsec:peak_parameter_dependence}
\label{subsec:frequency}

For fixed $s>0$ and a common frequency
$\omega_b=\omega_c=\omega$, the gain increments
satisfy
\begin{equation}
 \delta_h=\frac{1}{e^{\omega/T_h}-1}
 \sim e^{-\omega/T_h}
\end{equation}
as $\omega\to\infty$.
The expansions in
Sec.~\ref{subsec:weak_gain_expansion} give
\begin{align}
 F_{\mathrm{I,II}}
 &\sim A_s e^{-\omega/T_c},
 \nonumber\\
 F_{\mathrm{II,II}}
 &\sim c(s)e^{-\omega(1/T_b+1/T_c)}.
 \label{eq:high_frequency_asymptotics}
\end{align}
The leading contribution to
$F_{\mathrm{I,II}}$ depends only on the
cosmological temperature, whereas that to
$F_{\mathrm{II,II}}$ depends on both
horizon temperatures.

Since $M_0T_b\leq1/(8\pi)$ and
$M_0T_c\leq1/(24\pi)$, both gain increments
tend uniformly to zero throughout
$0<\lambda<1/9$.
The relative remainders in
Eq.~\eqref{eq:high_frequency_asymptotics}
therefore vanish uniformly.
If an exponential rate has a unique minimum
and is bounded away from that minimum outside
any neighborhood of it, every maximizing
sequence converges to the minimizing location.

For $F_{\mathrm{I,II}}$, the inverse temperature
$1/T_c$ diverges at both endpoints and has
a unique minimum at $\lambda_0$.
It follows that
\begin{equation}
 \lim_{\omega\to\infty}
 \lambda_{\mathrm{I,II}}^{\max}
 =\lambda_0.
 \label{eq:mixed_high_frequency_limit}
\end{equation}
The perturbative displacement estimate in
Eq.~\eqref{eq:peak_shift_perturbative}
provides further information about this
convergence. Define
\begin{equation}
 w=\omega M_0,
 \qquad
 B_h(\lambda)=\frac{1}{M_0T_h(\lambda)}.
\end{equation}
The gain derivatives satisfy
\begin{equation}
 \delta_h'=-wB_h'\delta_h(1+\delta_h).
 \label{eq:gain_frequency_derivative}
\end{equation}
At $\lambda_0$, we have
$B_c'=0$, $B_c''>0$, and $B_b'>0$.
Using Eqs.~\eqref{eq:weak_gain_Xi} and
\eqref{eq:weak_gain_main}, we obtain
\begin{align}
 \mathcal K_{\rm mix}'(\lambda_0)
 &\sim2wd(s)B_b'\delta_b^2\delta_c,
 \nonumber\\
 \Xi_c''(\lambda_0)
 &\sim-wA_sB_c''\delta_c.
 \label{eq:mixed_shift_derivative_scales}
\end{align}
Consequently,
\begin{equation}
 -\frac{\mathcal K_{\rm mix}'(\lambda_0)}
 {\Xi_c''(\lambda_0)}
 \sim
 \frac{2d(s)B_b'(\lambda_0)}
 {A_sB_c''(\lambda_0)}
 e^{-2wB_b(\lambda_0)}.
 \label{eq:mixed_shift_local_asymptotic}
\end{equation}
Thus the perturbative estimate of the
displacement decreases exponentially with
frequency.

For $F_{\mathrm{II,II}}$, the limiting
maximizer is determined by
\begin{equation}
 \lambda_\infty
 =\underset{0<\lambda<1/9}{\operatorname{argmin}}
 \left(\frac1{T_b}+\frac1{T_c}\right).
 \label{eq:high_frequency_limit_location}
\end{equation}
To establish its uniqueness, define
\begin{equation}
 x_h=\frac{r_h}{M_0},
 \qquad
 H_h(\lambda)=\frac{1}{M_0\kappa_h}
 =\frac{x_h^2}{|3-x_h|}.
\end{equation}
Differentiating with respect to $\lambda$
using the horizon equation
$\lambda=3(x_h-2)/x_h^3$ gives
\begin{equation}
 H_h''(\lambda)
 =\frac{x_h^8[(x_h-5)^2+5]}
 {12|3-x_h|^5}>0.
 \label{eq:inverse_temperature_convexity}
\end{equation}
Since $B_h=2\pi H_h$, the sum of the
inverse temperatures is strictly convex
and diverges at both endpoints.
It therefore has a unique global minimum,
which satisfies
\begin{equation}
 \frac{T_b'}{T_b^2}
 +\frac{T_c'}{T_c^2}=0.
\end{equation}
At $\lambda_0$, $T_c'=0$ and $T_b'<0$.
The minimum thus lies strictly below
$\lambda_0$. Numerical solution yields
\begin{equation}
 \lim_{\omega\to\infty}
 \lambda_{\mathrm{II,II}}^{\max}
 =\lambda_\infty\simeq0.043253.
\end{equation}

The two maximizing locations therefore remain
distinct in the high-frequency limit, even
though both maximum information values vanish.
Numerical verification of the convergence is
provided in Table~\ref{tab:high_frequency_peaks}
of Appendix~\ref{app:frequency_protocol}.

The quantity
\begin{equation}
 \left(\frac1{T_b}+\frac1{T_c}\right)^{-1}
\end{equation}
sets the exponential decay scale of
$F_{\mathrm{II,II}}$ at a common frequency.
A similar combination of inverse temperatures
appears in effective temperature descriptions
of SdS particle production%
~\cite{Shankaranarayanan2003}.
Here it originates from the product of two
independent thermal factors and does not
imply thermal equilibrium between the
horizons. Its origin is distinct from
effective temperature constructions based
on differences of inverse temperatures%
~\cite{BhattacharyaJoshi2022,Wu2024}.

For unequal frequencies, let
\begin{equation}
 \varrho=\frac{\omega_c}{\omega_b},
 \qquad
 \bar\omega=\sqrt{\omega_b\omega_c}.
\end{equation}
At fixed $\varrho>0$, the limit
$\bar\omega\to\infty$ gives
\begin{align}
 F_{\mathrm{II,II}}
 &\sim c(s)
 e^{-\bar\omega M_0\Psi_{\varrho}(\lambda)},
 \nonumber\\
 \Psi_{\varrho}(\lambda)
 &=\frac{B_b(\lambda)}{\sqrt{\varrho}}
 +\sqrt{\varrho}\,B_c(\lambda).
 \label{eq:weighted_rate}
\end{align}
Equation~\eqref{eq:inverse_temperature_convexity}
ensures that $\Psi_{\varrho}$ is strictly
convex. Since it also diverges at both
endpoints, its unique minimum determines
the limiting maximizing location
$\lambda_\infty(\varrho)$.

The stationarity condition reads
\begin{equation}
 B_b'+\varrho B_c'=0.
 \label{eq:weighted_stationarity}
\end{equation}
Since $B_b'(\lambda_0)>0$ and
$B_c'(\lambda_0)=0$, the minimum lies
below $\lambda_0$.
Implicit differentiation yields
\begin{equation}
 \frac{d\lambda_\infty}{d\varrho}
 =-\frac{B_c'}{B_b''+\varrho B_c''}>0,
 \label{eq:weighted_movement}
\end{equation}
where the derivatives are evaluated at
$\lambda_\infty(\varrho)$. Moreover,
Eq.~\eqref{eq:weighted_stationarity} gives
\begin{equation}
 \begin{aligned}
 \lim_{\varrho\to0^+}\lambda_\infty(\varrho)&=0,\\
 \lim_{\varrho\to\infty}\lambda_\infty(\varrho)
 &=\lambda_0.
 \end{aligned}
\end{equation}
Increasing the relative frequency of the
cosmological signal thus shifts the limiting
maximum toward the maximum of $T_c$.

The limiting location also depends on the frequency
held fixed as the geometry varies.
For a fixed common Bousso--Hawking frequency
$\widehat{\omega}$, the original Killing
frequency is $\omega=a(\lambda)\widehat{\omega}$,
where
\begin{equation}
 a(\lambda)=\sqrt{1-(9\lambda)^{1/3}}.
\end{equation}
The asymptotic expression becomes
\begin{equation}
 F_{\mathrm{II,II}}
 \sim c(s)e^{-2\pi M_0\widehat{\omega}J(\lambda)},
 \label{eq:normalized_high_frequency_response}
\end{equation}
with
\begin{equation}
 J(\lambda)=a(\lambda)
 [H_b(\lambda)+H_c(\lambda)].
 \label{eq:normalized_exponent_definition}
\end{equation}
As proved in Appendix~\ref{app:frequency_protocol},
$J(\lambda)$ decreases strictly and tends
to $6$ as $\lambda\to1/9$.
On any closed subinterval of the nondegenerate
regime, the maximizing location therefore
approaches its upper endpoint as
$\widehat{\omega}M_0\to\infty$.

At a fixed geometry, a consistent normalization
of time leaves $\omega_h/T_h$ and the gains
unchanged. The different limiting maxima arise
from selecting different families of modes
as the geometry varies, rather than from
a change of time normalization alone.

\subsection{Frequency compensation and exchange symmetry}
\label{sec:frequency_symmetry}

At a fixed nondegenerate SdS geometry,
the unequal horizon temperatures give unequal
gains at a common positive frequency.
Since each gain depends only on $\omega_h/T_h$,
this difference can be compensated by adjusting
the signal frequencies.

The condition $G_b=G_c$ is equivalent to
$\omega_b/T_b=\omega_c/T_c$, or
\begin{equation}
 \varrho_{\rm eq}
 =\frac{T_c}{T_b}
 =\frac{\kappa_c}{\kappa_b}.
 \label{eq:frequency_compensation}
\end{equation}
For the symmetric Gaussian input considered
here, Eq.~\eqref{eq:mixed_order_exact}
then gives
\begin{equation}
 \begin{aligned}
 F_{\mathrm{I,II}}&>F_{\mathrm{II,I}},
 &&\varrho<\varrho_{\rm eq},\\
 F_{\mathrm{I,II}}&=F_{\mathrm{II,I}},
 &&\varrho=\varrho_{\rm eq},\\
 F_{\mathrm{I,II}}&<F_{\mathrm{II,I}},
 &&\varrho>\varrho_{\rm eq}.
 \end{aligned}
 \label{eq:frequency_order_exact}
\end{equation}
These relations establish a unique crossing
of the two mixed values for $s>0$ and finite
positive frequencies.

\begin{figure}[tbp]
 \centering
 \sdsfigure[width=\columnwidth]
 {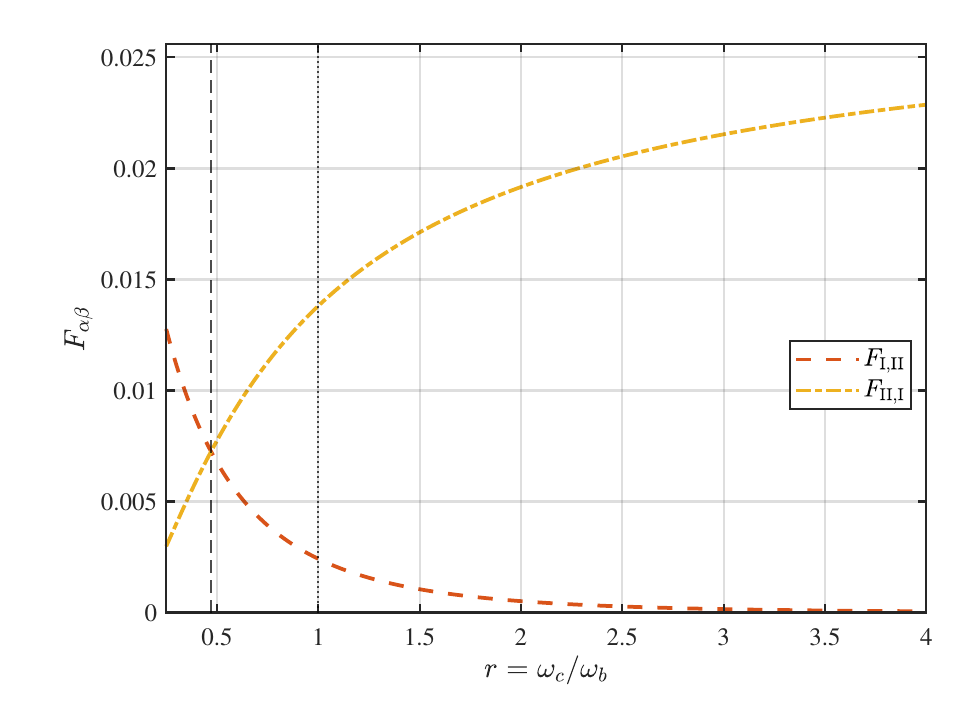}
 \caption{Tripartite interaction information
 of the two mixed reductions as a function
 of $\varrho=\omega_c/\omega_b$ at the
 reference geometry and $s=0.5$,
 with $\bar\omega M_0=0.05$ fixed.
 The vertical dashed and dotted lines indicate
 $\varrho=\varrho_{\rm eq}$ and
 $\varrho=1$, respectively.}
 \label{fig:relative_frequency}
\end{figure}

For the reference geometry,
$\varrho_{\rm eq}\simeq0.471073$.
At $\bar\omega M_0=0.05$, the corresponding
common gain is approximately $1.080315$.
Figure~\ref{fig:relative_frequency} shows
the reversal of the ordering across this
compensation ratio.

At fixed geometry and $\bar\omega$, the
transformation
$\varrho\mapsto\varrho_{\rm eq}^2/\varrho$
exchanges the two dimensionless frequencies
$\omega_b/T_b$ and $\omega_c/T_c$,
and hence the two gains.
Equation~\eqref{eq:gain_exchange} gives
\begin{equation}
 F_{\mathrm{I,II}}(\varrho)
 =
 F_{\mathrm{II,I}}
 \left(\frac{\varrho_{\rm eq}^{\,2}}{\varrho}\right).
 \label{eq:frequency_mirror}
\end{equation}
The two curves are therefore related by
reflection about
$\ln(\varrho/\varrho_{\rm eq})=0$
when expressed in terms of the logarithmic
frequency ratio.

Equal gains restore the exchange symmetry
of the selected reductions without
restoring additivity:
$\mathcal K_{\rm mix}=0$ while
$\mathcal K_{\rm same}>0$ for $s>0$.
The compensation condition depends only
on the gain formula, whereas the equality
of the two mixed values at compensation
follows from the exchange symmetry of the input.
The unique crossing and ordering reversal
proved here need not hold for asymmetric
inputs.

Frequency control can also approximate
the unit gain settings required by
Eq.~\eqref{eq:retained_reconstruction}.
At fixed geometry, for any $\epsilon>0$,
\begin{equation}
 G_h-1<\epsilon
 \quad\Longleftrightarrow\quad
 \omega_h>T_h\ln(1+\epsilon^{-1}).
 \label{eq:finite_control_threshold}
\end{equation}
At the reference point, increasing the
frequency of the controlled mode to
$\omega_hM_0=0.30$ in each of the two
reference preparations, while keeping
the other frequency unchanged, gives a
reconstructed $F_{\mathrm{II,II}}$ of
approximately $7.8331\times10^{-4}$ nats,
compared with the ideal value
$7.8090\times10^{-4}$ nats.
The relative deviation is approximately
$0.31\%$.

The reconstruction requires identical input
covariance matrices across the frequency
settings and remains conditional on the
independent amplifier model.

\section{Discussion and conclusions}
\label{sec:conclusions}

Although the two horizon transformations act
independently, their effects on tripartite interaction
information are nonadditive. For a pure input and
independent pure auxiliaries, the complementary
information relation allows the interaction information
involving both partner modes to be inferred from
the retained outputs at three gain settings with
the same input state. For the symmetric Gaussian
input considered here, the nonadditive contribution
is positive and increases with either gain when
$s>0$ and both gains exceed unity.
The ordering of the four tripartite interaction
informations follows from the sign of a mixed
partial derivative.

The different responses to the two horizon gains
place the maxima of $F_{\mathrm{II,II}}$ and
$F_{\mathrm{I,II}}$ on opposite sides of the
cosmological temperature maximum at $\Lambda M^2=1/18$.
As the common Killing frequency increases, their
maximizing locations approach distinct limits
determined by the sum of the two inverse temperatures
and the inverse cosmological temperature, respectively.
For the symmetric input, choosing
$\omega_c/\omega_b=T_c/T_b$ restores exchange symmetry
without eliminating the nonadditive contribution.

While the complementary relation follows from global
purity, the positivity and ordering depend on the
input covariance matrix and the choice of entropy.
The interaction information is not a measure of
entanglement. Local squeezing can reverse the sign
of $F_{\mathrm{II,II}}$, whereas collection losses
can change the sign of the inferred nonadditive
correction without modifying the underlying reduction
involving both partners. The present model describes
selected local horizon modes using independent
Gaussian amplifiers with vacuum auxiliaries.
Incorporating the complex reflection and transmission
amplitudes of the static region would allow the
effects of horizon amplification to be distinguished
from those of field propagation.

\appendix

\section{Field modes and Bogoliubov transformations}
\label{app:field_modes}

\subsection{Scalar field modes near the horizons}

A free, massless, minimally coupled scalar field
$\Phi$ in the SdS spacetime satisfies
\begin{equation}
 \Box\Phi=
 \frac{1}{\sqrt{-g}}
 \partial_\mu
 \left(\sqrt{-g}g^{\mu\nu}\partial_\nu\Phi\right)
 =0,
 \label{eq:KG}
\end{equation}
where $g=\det(g_{\mu\nu})$.
The static and spherical symmetries permit
the mode decomposition
\begin{equation}
 \Phi_{\omega\ell m}
 =\frac{\chi_{\omega\ell}(r)}{r}
 Y_{\ell m}(\theta,\phi)e^{-i\omega t}.
 \label{eq:mode_decomposition}
\end{equation}
Introducing the tortoise coordinate
$dr_*/dr=1/f(r)$ gives
\begin{equation}
 \frac{d^2\chi_{\omega\ell}}{dr_*^2}
 +[\omega^2-V_\ell(r)]\chi_{\omega\ell}=0,
 \label{eq:radial_equation}
\end{equation}
with
\begin{equation}
 V_\ell(r)
 =f(r)\left[
 \frac{\ell(\ell+1)}{r^2}
 +\frac{f'(r)}r
 \right].
 \label{eq:effective_potential}
\end{equation}

Since $f(r_h)=0$ and $f'(r_h)$ is finite at
either nondegenerate horizon,
\begin{equation}
 \lim_{r\to r_h}V_\ell(r)=0.
 \label{eq:potential_horizon_limit}
\end{equation}
For fixed $\omega>0$, the condition
$|V_\ell(r)|/\omega^2\ll1$ can therefore be
satisfied sufficiently close to the horizon.
In this region,
\begin{equation}
 \chi_{\omega\ell}(r_*)\sim e^{\pm i\omega r_*},
 \label{eq:near_horizon_solution}
\end{equation}
giving the two radial null modes
\begin{equation}
 e^{-i\omega(t-r_*)},
 \qquad
 e^{-i\omega(t+r_*)}.
 \label{eq:near_horizon_modes_appendix}
\end{equation}

The approximation does not eliminate scattering
throughout the static region, where the effective
potential generally remains nonzero.
The independence of the two selected horizon
transformations is an additional assumption
of Sec.~\ref{sec:physical_model}, rather than
a consequence of the local plane wave solutions.

\subsection{Thermal Bogoliubov coefficients}

Choose the local null coordinate $u_h$ for the
relevant mode branch and its regular counterpart
$X_h$, with orientation such that
\begin{equation}
 X_h=-\kappa_h^{-1}e^{-\kappa_h u_h}
\end{equation}
in the retained wedge. A positive Killing
frequency mode then has the local dependence
\begin{equation}
 e^{-i\omega_hu_h}
 =(-\kappa_hX_h)^{i\omega_h/\kappa_h}.
\end{equation}
Analytic continuation through the lower half
of the complex $X_h$ plane produces the
relative amplitude $e^{-\pi\omega_h/\kappa_h}$
across the horizon. Together with canonical
normalization, this gives the local thermal
coefficients%
~\cite{BhattacharyaJoshi2022,Wu2024}
\begin{equation}
 \tanh^2\eta_h
 =e^{-2\pi\omega_h/\kappa_h}
 =e^{-\omega_h/T_h}.
\end{equation}

To obtain the vacuum associated with the
analytic input operators in
Eq.~\eqref{eq:bog_inverse}, write
\begin{equation}
 |0\rangle_{a_he_h}
 =\sum_{n=0}^{\infty}c_n^{(h)}
 |n\rangle_{h,\mathrm I}
 |n\rangle_{h,\mathrm{II}}.
 \label{eq:vacuum_ansatz}
\end{equation}
The two annihilation conditions give
\begin{equation}
 c_{n+1}^{(h)}=\tanh\eta_h\,c_n^{(h)},
\end{equation}
and normalization yields
\begin{equation}
 c_n^{(h)}
 =\frac{\tanh^n\eta_h}{\cosh\eta_h}.
 \label{eq:vacuum_coefficients}
\end{equation}
Tracing over the partner mode, we obtain
\begin{equation}
 \rho_{h,\mathrm I}^{(0)}
 =(1-q_h)\sum_{n=0}^{\infty}
 q_h^n|n\rangle\langle n|,
 \qquad
 q_h=e^{-\omega_h/T_h}.
 \label{eq:thermal_reduction}
\end{equation}
The mean occupation is
\begin{equation}
 \overline n_h
 =\frac{q_h}{1-q_h}
 =G_h-1.
\end{equation}
This thermal reduction refers to the local
vacuum of the selected mode pair. It neither
requires nor establishes a global thermal
state of the SdS spacetime.

\section{Gaussian states and covariance matrices}
\label{app:preparation}
\label{app:full_cov}

\subsection{Construction of the Gaussian input}

In the quadrature order with all position
components preceding the momentum components,
define the orthogonal projectors
\begin{equation}
 P=\frac13
 \begin{pmatrix}
 1&1&1\\
 1&1&1\\
 1&1&1
 \end{pmatrix},
 \qquad
 P_\perp=I_3-P.
\end{equation}
Consider the covariance matrix $Q_x\oplus Q_p$,
where
\begin{align}
 Q_x&=e^{2s}P+e^{-2s}P_\perp,\nonumber\\
 Q_p&=e^{-2s}P+e^{2s}P_\perp.
 \label{eq:input_construction}
\end{align}
Both blocks are positive definite and satisfy
\begin{equation}
 Q_xQ_p=I_3.
\end{equation}
The squared symplectic eigenvalues of
$Q_x\oplus Q_p$ are the eigenvalues of $Q_xQ_p$.
Thus all symplectic eigenvalues equal one,
establishing the physicality and purity of
the Gaussian state.

The local quadrature variances are
\begin{equation}
 \nu_x^{(0)}=\frac{e^{2s}+2e^{-2s}}3,
 \qquad
 \nu_p^{(0)}=\frac{e^{-2s}+2e^{2s}}3.
 \label{eq:local_unsymmetrized_variances}
\end{equation}
Applying the same local symplectic rescaling
to each mode,
\begin{equation}
 x_j\mapsto\lambda_s x_j,\qquad
 p_j\mapsto p_j/\lambda_s,
 \qquad
 \lambda_s=
 \left(\frac{\nu_p^{(0)}}{\nu_x^{(0)}}\right)^{1/4},
\end{equation}
gives the equal local variances
$b_0=\sqrt{\nu_x^{(0)}\nu_p^{(0)}}$ and the
intermode correlations
\begin{align}
 z_1&=\frac{e^{2s}-e^{-2s}}3
 \sqrt{\frac{\nu_p^{(0)}}{\nu_x^{(0)}}},
 \nonumber\\
 z_2&=-\frac{e^{2s}-e^{-2s}}3
 \sqrt{\frac{\nu_x^{(0)}}{\nu_p^{(0)}}}.
 \label{eq:initial_parameters_constructed}
\end{align}
These expressions give
Eq.~\eqref{eq:initial_parameters}.
Returning to the interleaved quadrature
order yields the covariance matrix in
Eq.~\eqref{eq:explicit_initial_covariance}.

\subsection{Complete output covariance matrix}

The quadrature permutation from
$(A,B,C,E_b,E_c)$ to $(A,B,E_b,C,E_c)$ is
\begin{equation}
 \Pi=P_5\otimes I_2,
 \qquad
 P_5=
 \begin{pmatrix}
 1&0&0&0&0\\
 0&1&0&0&0\\
 0&0&0&1&0\\
 0&0&1&0&0\\
 0&0&0&0&1
 \end{pmatrix}.
 \label{eq:permutation}
\end{equation}

For each horizon, define
\begin{equation}
 D_h=
 \begin{pmatrix}
 D_{h,\mathrm I}&D_{h,\mathrm{II}}
 \end{pmatrix}
\end{equation}
and
\begin{equation}
 V_h=
 \begin{pmatrix}
 V_{h,\mathrm I}&\gamma_h Z_2\\
 \gamma_h Z_2&V_{h,\mathrm{II}}
 \end{pmatrix},
\end{equation}
where
\begin{equation}
 \gamma_h=(b_0+1)g_{h,\mathrm I}g_{h,\mathrm{II}}.
\end{equation}
The correlation block $\gamma_h Z_2$ follows
from applying $S_h$ to the local input
covariance $b_0I_2\oplus I_2$.

The block correlating the two horizon pairs is
\begin{equation}
 K=
 \begin{pmatrix}
 K_{\mathrm{I,I}}&K_{\mathrm{I,II}}\\
 K_{\mathrm{II,I}}&K_{\mathrm{II,II}}
 \end{pmatrix}.
\end{equation}
Using the blocks in
Eq.~\eqref{eq:reduction_blocks}, the complete
output covariance matrix is
\begin{equation}
 \sigma_{\mathrm{out}}=
 \begin{pmatrix}
 b_0I_2&D_b&D_c\\
 D_b^T&V_b&K\\
 D_c^T&K^T&V_c
 \end{pmatrix}.
 \label{eq:explicit_five_mode_covariance}
\end{equation}
Its mode order is
$(A,B_{\mathrm I},B_{\mathrm{II}},
C_{\mathrm I},C_{\mathrm{II}})$.
The tripartite covariance matrices in
Eq.~\eqref{eq:unified_reduction} are obtained
by selecting the corresponding principal
submatrices.

\section{Covariance determinants and information relations}
\label{app:determinants}

\subsection{Covariance determinants}

Subtracting the two purity identities in
Eq.~\eqref{eq:initial_purity_identities}
gives $b_0(z_1+z_2)=-z_1z_2$.
Substitution into either identity yields
\begin{equation}
 z_1z_2=-\frac{b_0^2-1}{2},
 \qquad
 z_1+z_2=\frac{b_0^2-1}{2b_0}.
 \label{eq:z_symmetric_functions}
\end{equation}
Hence
\begin{align}
 \mathsf s_1&\equiv z_1^2+z_2^2
 =(b_0^2-1)+\frac{(b_0^2-1)^2}{4b_0^2},
 \nonumber\\
 \mathsf s_2&\equiv z_1^2z_2^2
 =\frac{(b_0^2-1)^2}{4}.
 \label{eq:z_power_sums}
\end{align}

Grouping the position and momentum quadratures
separates each tripartite covariance matrix
into two $3\times3$ blocks.
Define
\begin{equation}
 \mathsf M(z)=
 \begin{pmatrix}
 b_0&g_{b,\alpha}z&g_{c,\beta}z\\
 g_{b,\alpha}z&\nu_{b,\alpha}
 &g_{b,\alpha}g_{c,\beta}z\\
 g_{c,\beta}z&g_{b,\alpha}g_{c,\beta}z
 &\nu_{c,\beta}
 \end{pmatrix}.
 \label{eq:xp_block}
\end{equation}
With $r_{\mathrm I}=1$ and $r_{\mathrm{II}}=-1$,
the two blocks are $\mathsf M(z_1)$ and
$\mathsf D_{\alpha\beta}\mathsf M(z_2)
\mathsf D_{\alpha\beta}$, where
\begin{equation}
 \mathsf D_{\alpha\beta}
 =\diag(1,r_\alpha,r_\beta).
\end{equation}
Since $\mathsf D_{\alpha\beta}^2=I_3$,
\begin{equation}
 \det\sigma_{AB_\alpha C_\beta}
 =\det\mathsf M(z_1)\det\mathsf M(z_2).
\end{equation}
The momentum signs therefore cancel in the
determinants, but must be retained when
calculating symplectic eigenvalues.

For the reference and one horizon output,
let $k=g_{h,\alpha}^2$ and $d=\nu_{h,\alpha}$.
The determinant is
\begin{equation}
 \det\sigma_{Ah_\alpha}
 =b_0^2d^2-b_0dk\mathsf s_1+k^2\mathsf s_2.
 \label{eq:reference_det_expansion}
\end{equation}
Substitution of the retained and partner
coefficients gives, in both cases,
\begin{equation}
 \det\sigma_{Ah_\alpha}
 =b_0^2+\Theta_sG_h(G_h-1),
\end{equation}
with $\Theta_s$ defined in
Eq.~\eqref{eq:reference_signal_det}.

Similarly, writing
$p=\nu_{b,\alpha}\nu_{c,\beta}$ and
$q=g_{b,\alpha}^2g_{c,\beta}^2$ gives
\begin{equation}
 \Gamma_{\alpha\beta}
 =p^2-pq\mathsf s_1+q^2\mathsf s_2.
 \label{eq:signal_det_expanded}
\end{equation}

For an independent verification of the
complementary determinant relation,
direct expansion yields
\begin{align}
 \det\mathsf M(z)
 &=b_0\nu_{b,\alpha}\nu_{c,\beta}
 +2g_{b,\alpha}^2g_{c,\beta}^2z^3
 \nonumber\\
 &\quad-
 \bigl(
 b_0g_{b,\alpha}^2g_{c,\beta}^2
 +g_{b,\alpha}^2\nu_{c,\beta}
 \nonumber\\
 &\qquad
 +g_{c,\beta}^2\nu_{b,\alpha}
 \bigr)z^2.
 \label{eq:three_mode_expansion}
\end{align}
Write this polynomial as $P(z)=a+cz^2+dz^3$
and let $u=z_1+z_2$, $v=z_1z_2$.
Since $z_k^2=uz_k-v$, one has
\begin{align}
 P(z_k)&=a_0+a_1z_k,\nonumber\\
 a_0&=a-cv-duv,\nonumber\\
 a_1&=cu+d(u^2-v).
\end{align}
It follows that
\begin{equation}
 P(z_1)P(z_2)=a_0^2+a_0a_1u+a_1^2v.
\end{equation}
Using Eq.~\eqref{eq:z_symmetric_functions}
and the output coefficients gives
\begin{equation}
 \prod_{k=1}^2\det\mathsf M(z_k)
 =\Gamma_{\bar\alpha\bar\beta},
 \label{eq:three_mode_crosscheck}
\end{equation}
in agreement with Eq.~\eqref{eq:three_mode_det}.

\subsection{Monotonicity of the individual contributions}

The determinant expressions give
\begin{align}
 I_2(A:h_\alpha)
 &=\ln(b_0\nu_{h,\alpha})
 -\frac12\ln\Gamma_{Ah},
 \nonumber\\
 I_2(B_\alpha:C_\beta)
 &=\ln(\nu_{b,\alpha}\nu_{c,\beta})
 -\frac12\ln\Gamma_{\alpha\beta}.
 \label{eq:closed_forms}
\end{align}
Let
\begin{equation}
 a_s=\frac{(b_0^2-1)^2}{4b_0},
 \qquad
 \zeta_h=G_h(G_h-1).
\end{equation}
Equation~\eqref{eq:Xi_closed_form} becomes
\begin{equation}
 \Xi_h=\ln
 \frac{b_0^2+(\Theta_s+a_s)\zeta_h}
 {b_0^2+\Theta_s\zeta_h}.
\end{equation}
Differentiation yields
\begin{equation}
 \frac{\partial\Xi_h}{\partial G_h}
 =
 \frac{a_sb_0^2(2G_h-1)}
 {[b_0^2+(\Theta_s+a_s)\zeta_h]
 [b_0^2+\Theta_s\zeta_h]}.
 \label{eq:Xi_derivative}
\end{equation}
The derivative is strictly positive for
$s>0$ and finite $G_h\geq1$.
Moreover,
\begin{equation}
 \lim_{G_h\to\infty}\Xi_h
 =\ln\frac{\Theta_s+a_s}{\Theta_s}
 =\ln\frac{4b_0^2}{(b_0+1)(3b_0-1)}.
 \label{eq:Xi_saturation}
\end{equation}

\subsection{Pairwise separability}

For a two-mode Gaussian state with
covariance matrix
\begin{equation}
 \sigma=
 \begin{pmatrix}
 \sigma_1&C_{12}\\
 C_{12}^T&\sigma_2
 \end{pmatrix},
\end{equation}
the smallest symplectic eigenvalue after
partial transposition, $\widetilde\nu_-$,
determines separability through the condition
$\widetilde\nu_-\geq1$~\cite{Simon2000}.

The squared symplectic eigenvalues have
product $\det\sigma$ and sum
\begin{equation}
 \Delta=\det\sigma_1+\det\sigma_2+2\det C_{12}.
\end{equation}
Partial transposition leaves $\det\sigma$
unchanged and replaces $\Delta$ with
$\Delta-4\det C_{12}$.
At fixed positive product, the smaller
root decreases as the sum increases.
Consequently, $\det C_{12}\geq0$ implies
$\widetilde\nu_-\geq\nu_-\geq1$.

For the pair $Ah_{\mathrm{II}}$,
\begin{equation}
 \det D_{h,\mathrm{II}}
 =-(G_h-1)z_1z_2
 =\frac12(G_h-1)(b_0^2-1)\geq0.
\end{equation}
Both reference--partner pairs are therefore
separable. Nevertheless,
$I_2(A:h_{\mathrm{II}})>0$ for $s>0$
and $G_h>1$, since the corresponding
cross blocks are nonzero.

The two mixed output pairs
$B_{\mathrm I}C_{\mathrm{II}}$ and
$B_{\mathrm{II}}C_{\mathrm I}$ are also
separable, since their cross block
determinants are
$-G_b(G_c-1)z_1z_2$ and
$-(G_b-1)G_cz_1z_2$, respectively.

At the reference parameters,
$I_2(A:B_{\mathrm{II}})\simeq0.06542$
and $I_2(A:C_{\mathrm{II}})\simeq0.01033$
nats.
The corresponding retained pairs are
entangled, with logarithmic negativities
$E_N(A:B_{\mathrm I})\simeq0.23459$
and $E_N(A:C_{\mathrm I})\simeq0.40039$.
Thus the correlations entering the tripartite
interaction information need not originate
from pairwise entanglement.

\section{Proof of the mixed derivative sign rule}
\label{app:joint_signs}

For the covariance matrix in
Eq.~\eqref{eq:noise_covariance},
the interaction information satisfies
\begin{equation}
 \mathcal F(x,y)
 =I_2(B:C)-I_2(B:C\mid A),
\end{equation}
where
\begin{align}
 I_2(B:C\mid A)
 &=S_2(AB)+S_2(AC)\nonumber\\
 &\quad-S_2(A)-S_2(ABC).
\end{align}

Taking the Schur complement of $b_0I_2$
gives the diagonal offset and cross entry
\begin{equation}
 a_k^{\rm cond}=b_0-\frac{z_k^2}{b_0},
 \qquad
 z_k^{\rm cond}=z_k-\frac{z_k^2}{b_0}.
\end{equation}
The corresponding determinant ratios yield
\begin{align}
 \mathcal F(x,y)
 &=\frac12\sum_{k=1}^2
 \left[
 \ln\left(
 1-\frac{(z_k^{\rm cond})^2}
 {(a_k^{\rm cond}+x)(a_k^{\rm cond}+y)}
 \right)
 \right.
 \nonumber\\
 &\qquad\left.
 -\ln\left(
 1-\frac{z_k^2}{(b_0+x)(b_0+y)}
 \right)
 \right].
 \label{eq:noise_log}
\end{align}
Both logarithm arguments are positive by
positive definiteness of the covariance and
its Schur complement. Equation~\eqref{eq:noise_log}
also gives $\mathcal F(x,y)\to0$ and
$\partial_x\mathcal F(x,y)\to0$ as $y\to\infty$
at fixed $x$.

Let $\Delta_k=b_0^2-z_k^2$.
The position and momentum blocks of the pure
input are inverses. By the block inverse identity,
the inverse of the Schur complement in one
quadrature equals the principal $B,C$ block
of the opposite quadrature.
Thus, with $j=3-k$,
\begin{equation}
 a_k^{\rm cond}=\frac{b_0}{\Delta_j},
 \qquad
 z_k^{\rm cond}=-\frac{z_j}{\Delta_j}.
 \label{eq:conditional_inverse}
\end{equation}
Furthermore, Eq.~\eqref{eq:z_symmetric_functions}
gives
\begin{equation}
 \Delta_k-1
 =z_k^2\frac{b_0-z_k}{b_0+z_k}>0
 \label{eq:quadrature_gap}
\end{equation}
for $s>0$.

For constants $a>|z|$,
\begin{equation}
 \partial_x\partial_y
 \ln\left[
 1-\frac{z^2}{(a+x)(a+y)}
 \right]
 =-\frac{z^2}{[(a+x)(a+y)-z^2]^2}.
\end{equation}
Using this identity in Eq.~\eqref{eq:noise_log}
and reindexing the conditional contribution
according to Eq.~\eqref{eq:conditional_inverse}
give
\begin{align}
 \mathcal F_{xy}(x,y)
 &=\frac12\sum_{k=1}^2 z_k^2
 \left[
 \frac{1}{[\Delta_k+b_0(x+y)+xy]^2}
 \right.
 \nonumber\\
 &\qquad\left.
 -\frac{1}{[1+b_0(x+y)+\Delta_kxy]^2}
 \right].
 \label{eq:noise_derivative}
\end{align}
The positive denominator expressions differ
before squaring by
\begin{equation}
 (\Delta_k-1)(1-xy).
\end{equation}
Since $\Delta_k>1$ for both quadratures,
each term has the sign of $xy-1$.
This proves Eq.~\eqref{eq:kernel_sign}
for $s>0$ and $x,y\geq0$.
For $s=0$, all cross correlations vanish
and $\mathcal F_{xy}=0$.

\section{Expansion near unit gain}
\label{app:small_gain}

\subsection{Leading term of $\mathcal K_{\rm same}$}

Let $\delta_h=G_h-1$ and
$\delta_+=\delta_b+\delta_c$.
The local variances of the partner modes are
\begin{equation}
 u_h=1+(b_0+1)\delta_h.
\end{equation}
Their cross entries are
$z_k\sqrt{\delta_b\delta_c}$, up to
the momentum signs that cancel in the
determinants.

Taking the Schur complement of the reference
block changes the local variances to
$u_h-z_k^2\delta_h/b_0$ and the cross entry to
\begin{equation}
 \left(z_k-\frac{z_k^2}{b_0}\right)
 \sqrt{\delta_b\delta_c}.
\end{equation}
This is a determinant factorization, rather
than a physical partial trace.

The resulting interaction information is
\begin{align}
 \mathcal K_{\rm same}
 &=\frac12\sum_{k=1}^2
 \ln\frac{1-R_k^{\rm cond}}{1-R_k},
 \nonumber\\
 R_k&=\frac{z_k^2\delta_b\delta_c}{u_bu_c},
 \nonumber\\
 R_k^{\rm cond}
 &=\frac{(z_k-z_k^2/b_0)^2\delta_b\delta_c}
 {(u_b-z_k^2\delta_b/b_0)
  (u_c-z_k^2\delta_c/b_0)}.
 \label{eq:weak_gain_schur}
\end{align}
At fixed input, both $R_k$ and $R_k^{\rm cond}$
are $O(\delta_b\delta_c)$.
Expansion of the logarithms gives
\begin{equation}
 \mathcal K_{\rm same}
 =c(s)\delta_b\delta_c
 +O(\delta_b\delta_c\delta_+),
\end{equation}
where
\begin{align}
 c(s)
 &=\frac12\sum_{k=1}^2
 \left[z_k^2-(z_k-z_k^2/b_0)^2\right]
 \nonumber\\
 &=\frac{(b_0^2-1)^2
 (11b_0^4+6b_0^2-1)}
 {32b_0^6}.
 \label{eq:weak_gain_same_coefficient}
\end{align}
The final equality follows from the symmetric
functions in Eqs.~\eqref{eq:z_symmetric_functions}
and \eqref{eq:z_power_sums}.

\subsection{Leading term of $\mathcal K_{\rm mix}$}

The mixed correction can be expressed as
\begin{equation}
 \mathcal K_{\rm mix}
 =\mathcal F(q_b,q_c^{-1})
 -\mathcal F(0,q_c^{-1}).
\end{equation}
Its mixed partial derivative is
\begin{equation}
 \partial_{q_b}\partial_{q_c}\mathcal K_{\rm mix}
 =-q_c^{-2}\mathcal F_{xy}(q_b,q_c^{-1}).
\end{equation}
After substituting
Eq.~\eqref{eq:noise_derivative} and multiplying
the denominator expressions by $q_c$, the
two factors become
\begin{align}
 &b_0(1+q_bq_c)+q_b+\Delta_kq_c,
 \nonumber\\
 &b_0(1+q_bq_c)+q_c+\Delta_kq_b.
\end{align}
Their difference is
$(\Delta_k-1)(q_c-q_b)$ and both tend to $b_0$
as $q_b,q_c\to0$.
Expanding the inverse squares gives
\begin{equation}
 \partial_{q_b}\partial_{q_c}\mathcal K_{\rm mix}
 =(q_c-q_b)[2d(s)+O(q_b+q_c)],
\end{equation}
where
\begin{align}
 d(s)&=\frac1{2b_0^3}
 \sum_{k=1}^2 z_k^2(\Delta_k-1)
 \nonumber\\
 &=\frac{(b_0^2-1)^2
 (3b_0^4+6b_0^2-1)}
 {32b_0^7}.
 \label{eq:weak_gain_mix_coefficient}
\end{align}
Since $\mathcal K_{\rm mix}$ vanishes on
both axes, integration gives the leading term
$d(s)q_bq_c(q_c-q_b)$.

The mixed correction is analytic near the
origin and antisymmetric under gain exchange.
It vanishes on both axes and on the diagonal
$q_b=q_c$. It therefore admits the factorization
\begin{equation}
 \mathcal K_{\rm mix}
 =q_bq_c(q_c-q_b)
 \left[d(s)+O(q_b+q_c)\right].
\end{equation}
Substitution of $q_h=\delta_h/(1+\delta_h)$
gives
\begin{align}
 \mathcal K_{\rm mix}
 &=d(s)\delta_b\delta_c(\delta_c-\delta_b)
 \nonumber\\
 &\quad+O\bigl(
 \delta_b\delta_c|\delta_c-\delta_b|\delta_+
 \bigr).
\end{align}
The factorized remainder remains valid when
the two gain increments are nearly equal.

\subsection{Dependence on the input covariance matrix}

For an arbitrary fixed Gaussian input, denote
the reference block by $V_A$ and the input
cross blocks by $C_{AB}$, $C_{AC}$,
and $C_{BC}$. Define
\begin{equation}
 C_{BC\mid A}
 =C_{BC}-C_{AB}^TV_A^{-1}C_{AC}.
\end{equation}
As $\delta_+\to0$, the partner covariance
blocks approach $I_2$, while the cross block is
\begin{equation}
 \sqrt{\delta_b\delta_c}\,Z_2C_{BC}Z_2.
\end{equation}
The mutual information of two Gaussian modes
with covariance blocks $U$, $W$, and $C$
can be written as
\begin{equation}
 I_2=-\frac12
 \ln\det(I_2-U^{-1}CW^{-1}C^T).
\end{equation}
Applying this expression to the unconditional
and conditional covariance blocks gives
\begin{align}
 F_{\mathrm{II,II}}
 &=\frac{\delta_b\delta_c}{2}
 \left(
 \Vert C_{BC}\Vert_F^2
 -\Vert C_{BC\mid A}\Vert_F^2
 \right)
 \nonumber\\
 &\quad+O(\delta_b\delta_c\delta_+),
 \label{eq:arbitrary_weak}
\end{align}
where $\Vert C\Vert_F^2=\tr(CC^T)$.
This result does not require purity of the
Gaussian input.

Consider applying the same local squeezing
$\diag(e^\xi,e^{-\xi})$ to all three input
modes before amplification.
The purity and permutation symmetry of the
input are preserved, but the leading coefficient
becomes
\begin{equation}
 \frac12\sum_{k=1}^2
 e^{4(-1)^{k+1}\xi}
 \left[z_k^2-(z_k-z_k^2/b_0)^2\right].
 \label{eq:squeezed_sign}
\end{equation}
For $s>0$, the first bracket is positive and
the second negative. A sufficiently negative
$\xi$ therefore reverses the sign of the
leading coefficient.

For example, at $s=0.5$ and $\xi=-0.5$,
the coefficient is approximately $-1.25150$.
Using the reference gains, the full covariance
matrix gives
$F_{\mathrm{II,II}}\simeq-0.00301522$ nats,
compared with $0.00078090$ nats at $\xi=0$.
Thus purity and permutation symmetry alone
are insufficient to guarantee positivity.

\section{Geometric limits and frequency normalization}
\label{app:vacuum_limits}
\label{app:frequency_protocol}

\subsection{Geometric limits}

At fixed $\Lambda>0$ and positive Killing
frequency $\omega_b$, the limit $M\to0^+$
gives
\begin{equation}
 r_b\sim2M,\qquad
 \kappa_b\sim\frac1{4M},\qquad
 G_b\sim\frac1{8\pi M\omega_b}.
 \label{eq:small_mass_channel_limit}
\end{equation}
Although the metric approaches de Sitter
spacetime away from $r=0$, the selected
black hole channel has a singular large
gain limit. At exactly $M=0$, the black
hole horizon and its associated mode
pair are absent.

At fixed $M>0$, the limit $\Lambda\to0^+$
instead gives
\begin{equation}
 r_c\sim\sqrt{\frac3\Lambda},
 \qquad
 \kappa_c\sim\sqrt{\frac\Lambda3},
 \qquad
 G_c\to1.
 \label{eq:zero_lambda_channel_limit}
\end{equation}
The cosmological channel approaches the
identity, while the black hole surface
gravity approaches $1/(4M)$.

When the horizons coalesce at finite positive
$\Lambda$, their surface gravities satisfy
\begin{align}
 \kappa_b&=
 \frac{\Lambda(r_c-r_b)(2r_b+r_c)}{6r_b},
 \nonumber\\
 \kappa_c&=
 \frac{\Lambda(r_c-r_b)(r_b+2r_c)}{6r_c}.
 \label{eq:coalescing_surface_gravities}
\end{align}
Both vanish in the original Killing
normalization. Thus $G_b,G_c\to1$
at fixed positive Killing frequencies.

This limit depends on the frequency protocol.
Under a constant time rescaling $t'=c_tt$,
\begin{equation}
 \omega_h'=\frac{\omega_h}{c_t},
 \qquad
 \kappa_h'=\frac{\kappa_h}{c_t},
 \qquad
 \frac{\omega_h'}{\kappa_h'}
 =\frac{\omega_h}{\kappa_h}.
 \label{eq:time_rescaling_invariance}
\end{equation}
A consistent change of time normalization
therefore leaves the gain unchanged.

\subsection{Bousso--Hawking normalization}

The static geodesic radius is
$r_g=(3M/\Lambda)^{1/3}$, where $f'(r_g)=0$.
The Bousso--Hawking normalization uses
a Killing vector with unit timelike norm
at $r_g$~\cite{BoussoHawking1996,
ChoudhuryPadmanabhan2007},
\begin{align}
 \widehat\xi&=\frac{\partial_t}{\sqrt{f(r_g)}},
 \nonumber\\
 \widehat\kappa_h&=\frac{\kappa_h}{\sqrt{f(r_g)}},
 \qquad
 \widehat\omega_h=\frac{\omega_h}{\sqrt{f(r_g)}}.
 \label{eq:BH_normalization}
\end{align}
The normalization factor is determined by
\begin{equation}
 f(r_g)=1-(9M^2\Lambda)^{1/3}.
 \label{eq:f_rg}
\end{equation}

At fixed $\Lambda$, the normalized surface
gravities approach $\sqrt{\Lambda}$
as the horizons coalesce.
At fixed $\widehat\omega_h>0$, the limiting
gain is therefore
\begin{equation}
 \lim G_h=
 \frac1{1-\exp(-2\pi\widehat\omega_h/
 \sqrt{\Lambda})}.
 \label{eq:normalized_nariai_gain}
\end{equation}
The difference from the unit gain limit
at fixed Killing frequency arises from
the different mode frequencies selected
as the geometry varies. These expressions
describe limits through nondegenerate
geometries, rather than a mode construction
in the exactly degenerate spacetime.

\subsection{Monotonicity of the normalized decay rate}

At fixed $M=M_0$, define
\begin{equation}
 u=x_b+x_c,\qquad z=(9\lambda)^{1/3}.
 \label{eq:protocol_root_variables}
\end{equation}
The third root of the horizon equation is
$-u$. The relations between its roots give
\begin{align}
 x_bx_c&=\frac{2u^2}{u+2},
 \qquad
 \lambda=\frac{3(u+2)}{u^3},
 \nonumber\\
 (x_c-x_b)^2&=\frac{u^2(u-6)}{u+2}.
 \label{eq:protocol_u_relations}
\end{align}
Since $d\lambda/du=-6(u+3)/u^4<0$,
$u$ decreases from infinity toward $6$
as $\lambda$ increases toward $1/9$.

Using $H_b=x_b^2/(3-x_b)$ and
$H_c=x_c^2/(x_c-3)$ gives
\begin{align}
 H_b+H_c
 &=(x_c-x_b)
 \left[
 1+\frac9{(x_c-3)(3-x_b)}
 \right],
 \nonumber\\
 (x_c-3)(3-x_b)
 &=\frac{(u-6)(u+3)}{u+2}.
 \label{eq:protocol_H_sum}
\end{align}
Together with
\begin{equation}
 1-z^3=\frac{(u-6)(u+3)^2}{u^3},
\end{equation}
these relations yield
\begin{equation}
 J^2=(1-z)(H_b+H_c)^2
 =\frac{u(u+6)^2}
 {(u+2)(1+z+z^2)}.
 \label{eq:normalized_exponent_identity}
\end{equation}

The factor $u(u+6)^2/(u+2)$ increases
strictly with $u>6$, whereas
$1+z+z^2$ increases strictly with $z>0$.
Since $u$ decreases and $z$ increases
with $\lambda$, $J(\lambda)$ decreases
strictly throughout $0<\lambda<1/9$.
At coalescence, $u\to6$ and $z\to1$,
giving
\begin{equation}
 J\to6,\qquad
 \frac1{\widehat T_b}+\frac1{\widehat T_c}
 \to12\pi M_0.
 \label{eq:normalized_inverse_temperature_limit}
\end{equation}

On any closed subinterval of the nondegenerate
regime, the relative remainder in
Eq.~\eqref{eq:normalized_high_frequency_response}
vanishes uniformly as $\widehat\omega\to\infty$.
Strict monotonicity of $J$ then implies
that the maximizing location approaches
the upper endpoint of that subinterval.

\subsection{Supplementary numerical results}

\begin{figure*}[!tp]
 \centering
 \begin{minipage}[t]{0.48\textwidth}
 \centering
 \sdsfigure[width=\linewidth]{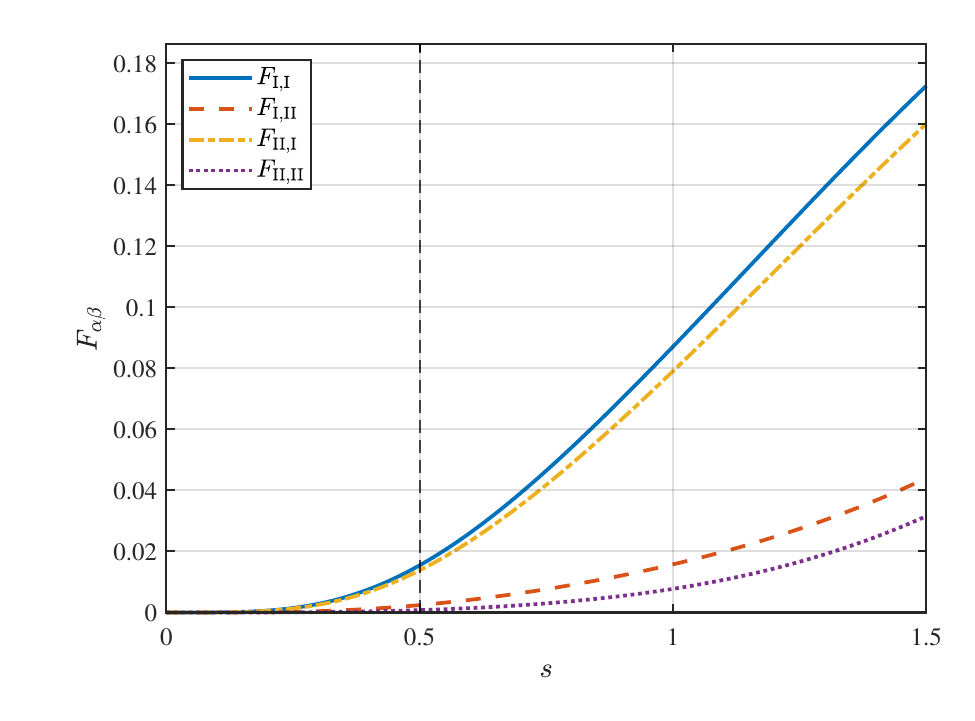}
 \caption{Tripartite interaction information
 as a function of $s$ at the reference
 geometry and frequencies.}
 \label{fig:sq1}
 \end{minipage}\hfill
 \begin{minipage}[t]{0.48\textwidth}
 \centering
 \sdsfigure[width=\linewidth]{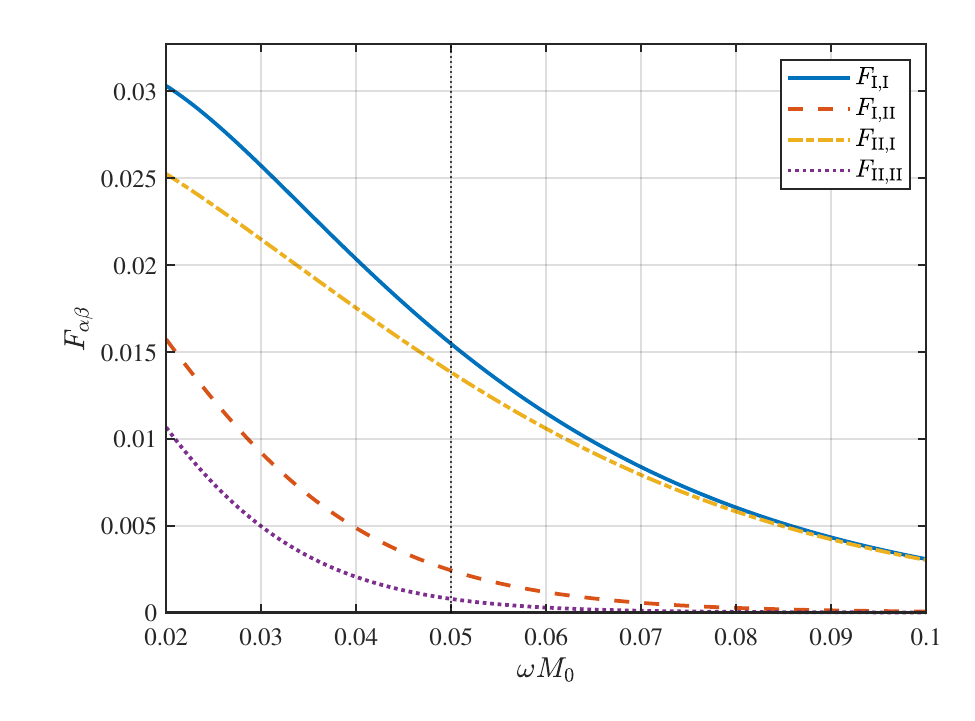}
 \caption{Tripartite interaction information
 as a function of the common Killing
 frequency at the reference geometry
 and $s=0.5$.}
 \label{fig:common_frequency}
 \end{minipage}
\end{figure*}

Figures~\ref{fig:sq1} and
\ref{fig:common_frequency} show the
dependence of the four interaction
informations on the initial squeezing
and common frequency, respectively.
All four quantities increase over the
sampled interval $0<s\leq1.5$ and
decrease over the sampled frequency
interval $0.02\leq\omega M_0\leq0.10$.

At the reference parameters, the mutual
information losses are
\begin{equation}
 \begin{gathered}
 L_{BC}\simeq0.0749661,\qquad L_B\simeq0.0516466,\\
 L_C\simeq0.0078745
 \end{gathered}
\end{equation}
in nats. Equation~\eqref{eq:loss_balance}
then gives $F_{\mathrm{I,I}}\simeq0.0154450$
nats.

\begin{table}[!tbp]
 \caption{Maximizing locations of
 $F_{\mathrm{II,II}}$ at $s=0.5$,
 obtained from the full expression
 and the leading product
 $\delta_b\delta_c$. The last column
 gives the full maximum value in nats.}
 \label{tab:high_frequency_peaks}
 \begin{ruledtabular}
 \begin{tabular}{cccc}
 $\omega M_0$ & Full & Leading & Maximum value\\
 \hline
 0.05 & 0.045469 & 0.041544 & $7.930\times10^{-4}$\\
 0.10 & 0.043795 & 0.042947 & $4.169\times10^{-6}$\\
 0.15 & 0.043359 & 0.043197 & $1.737\times10^{-8}$\\
 0.20 & 0.043273 & 0.043243 & $6.934\times10^{-11}$\\
 0.50 & 0.043253 & 0.043253 & $2.643\times10^{-25}$\\
 1.00 & 0.043253 & 0.043253 & $2.450\times10^{-49}$\\
 \end{tabular}
 \end{ruledtabular}
\end{table}

For the full expression in
Table~\ref{tab:high_frequency_peaks},
we evaluate Eq.~\eqref{eq:weak_gain_schur}
using $\delta_h=q_h/(1-q_h)$.
The logarithmic difference is computed as
$\operatorname{log1p}(-R_k^{\rm cond})
-\operatorname{log1p}(-R_k)$, where
$\operatorname{log1p}(v)=\ln(1+v)$.
This avoids subtracting nearly equal
logarithmic determinants.
The tabulated maximizing locations and
information values were verified at
90-digit working precision.

At $\lambda=0.05$, the Killing frequency
$\omega M_0=0.05$ corresponds to
$\widehat\omega M_0\simeq0.10343069$.
Both give
$F_{\mathrm{II,II}}\simeq0.0007809024$
nats at this geometry.
Holding the normalized frequency fixed
and sampling 1091 equally spaced points
in $[0.001,0.11]$ gives the largest
sampled value $0.00347635$ nats
at $\lambda=0.11$.

\begin{table}[!tbp]
 \caption{Frequency compensation ratio,
 common mixed interaction information
 $F_*=F_{\mathrm{I,II}}=F_{\mathrm{II,I}}$,
 and nonadditive contribution
 $\mathcal K_{\rm same}$ at equal gains.
 Here $M=M_0$, $s=0.5$, and
 $\bar\omega M_0=0.05$.
 Both information quantities are in nats.}
 \label{tab:compensation}
 \begin{ruledtabular}
 \begin{tabular}{cccc}
 $\lambda$ & $T_c/T_b$ & $F_*$ &
 $\mathcal K_{\rm same}$\\
 \hline
 0.01 & 0.212556 & 0.005663 & 0.000728\\
 0.03 & 0.360835 & 0.007766 & 0.001384\\
 0.05 & 0.471073 & 0.007250 & 0.001203\\
 0.07 & 0.576123 & 0.005320 & 0.000642\\
 0.09 & 0.696312 & 0.002178 & 0.000106\\
 \end{tabular}
 \end{ruledtabular}
\end{table}

Table~\ref{tab:compensation} gives the
compensation ratios and information quantities
at equal gains for several geometries.

For the finite frequency reconstruction
at the reference geometry, increasing the
controlled frequency to $\omega_hM_0=0.30$
gives residual gain increments of
$2.2475\times10^{-5}$ and
$1.3568\times10^{-10}$ for the black hole
and cosmological channels, respectively.
Keeping the other mode at its reference
frequency in each preparation gives a
reconstructed value of $0.0007833099$
nats, compared with the ideal value of
$0.0007809024$ nats.
The relative deviation is approximately
$0.31\%$.

\section{Effects of collection losses}
\label{subsec:readout}
\label{app:collection_losses}

To model imperfect collection, each retained
output is mixed with an independent vacuum
at a beam splitter of power transmissivity
$\tau_h\in[0,1]$~\cite{Weedbrook2012}.
Since these local channels act only on
the retained outputs, the reduced state
of the reference and both partners is unchanged.

Let $R_\tau(G_b,G_c)$ denote the interaction
information of the reference and the two
collected outputs at fixed transmissivities
$(\tau_b,\tau_c)$. Define
\begin{align}
 D_\tau
 &=R_\tau(G_b,1)+R_\tau(1,G_c)
 \nonumber\\
 &\quad-R_\tau(G_b,G_c)-R_\tau(1,1).
 \label{eq:loss_contrast}
\end{align}
The last term removes the contribution
present when both amplifiers have unit gain.
For ideal collection,
$D_\tau=\mathcal K_{\rm same}$.

For $\tau_h>0$, the combined amplifier
and loss channel has the signal coefficient
$\sqrt{\tau_hG_h}$ and adds vacuum noise
of variance $\tau_h(G_h-1)+1-\tau_h$.
The effective noise after removing the
signal coefficient is therefore
\begin{equation}
 \epsilon_h(G_h)
 =1+\frac{1/\tau_h-2}{G_h}.
 \label{eq:loss_noise}
\end{equation}
Hence
\begin{equation}
 R_\tau(G_b,G_c)
 =\mathcal F(\epsilon_b(G_b),\epsilon_c(G_c)).
\end{equation}
Equation~\eqref{eq:loss_contrast} becomes
\begin{align}
 D_\tau
 &=-\int_{\epsilon_b(1)}^{\epsilon_b(G_b)}
 dx
 \nonumber\\
 &\qquad\times
 \int_{\epsilon_c(1)}^{\epsilon_c(G_c)}
 dy\,\mathcal F_{xy}(x,y).
 \label{eq:loss_integral}
\end{align}

For $\tau_h>1/2$, the effective noise
increases toward unity from below.
For $0<\tau_h<1/2$, it decreases toward
unity from above. At $\tau_h=1/2$,
the noise is independent of $G_h$.

The derivative sign rule in
Eq.~\eqref{eq:kernel_sign} therefore gives
\begin{equation}
 \begin{aligned}
 D_\tau&>0,
 &&\tau_b,\tau_c>1/2,\\
 D_\tau&=0,
 &&\tau_b=1/2\ \text{or}\ \tau_c=1/2,\\
 D_\tau&<0,
 &&0<\tau_b,\tau_c<1/2,
 \end{aligned}
 \label{eq:readout_signs}
\end{equation}
for $s>0$ and finite $G_b,G_c>1$.
If either retained mode is completely lost,
$D_\tau=0$. When the two transmissivities
lie on opposite sides of $1/2$, the sign
depends on the integration limits in
Eq.~\eqref{eq:loss_integral}.

At the reference parameters, reducing
both transmissivities from unity to
$0.75$ and then to $0.25$ changes $D_\tau$
from $7.8090\times10^{-4}$ to
$4.7776\times10^{-5}$ and then to
$-6.7533\times10^{-6}$ nats.
The underlying partner reduction remains
unchanged.

The sign reversal thus concerns the
inferred nonadditive correction rather
than the actual value of
$F_{\mathrm{II,II}}$.
Collection loss should also be distinguished
from scattering between the horizons,
where transmission probabilities alone
do not specify the output covariance matrix.

\section{Comparison with von Neumann entropy}
\label{app:entropy_comparison}
\label{subsec:entropy_dependence}

For an $m$-mode Gaussian state with
symplectic eigenvalues $\mu_j\geq1$,
the von Neumann entropy is%
~\cite{Weedbrook2012,SerafiniIlluminatiDeSiena2004}
\begin{align}
 S_1(X)&=\sum_{j=1}^m h(n_j),
 \qquad n_j=\frac{\mu_j-1}{2},
 \nonumber\\
 h(n)&=(n+1)\ln(n+1)-n\ln n,
 \label{eq:von_neumann_gaussian_entropy}
\end{align}
where $0\ln0=0$.
The symplectic eigenvalues are obtained
from the full covariance matrix without
discarding the momentum signs.

Let
\begin{equation}
 F^{(1)}_{\alpha\beta}
 =I_3^{(1)}(A:B_\alpha:C_\beta),
 \qquad
 F^{(2)}_{\alpha\beta}=F_{\alpha\beta},
\end{equation}
where $I_3^{(1)}$ is defined by
Eq.~\eqref{eq:tripartite_information}
with $S_2$ replaced by $S_1$.
At the reference parameters, the values
in the order
$(\mathrm{I,I}),(\mathrm{I,II}),
(\mathrm{II,I}),(\mathrm{II,II})$
are, in nats,
\begin{align}
 \boldsymbol F^{(2)}
 &\simeq(0.015445,0.002419,\nonumber\\
 &\qquad 0.013807,0.000781),
 \nonumber\\
 \boldsymbol F^{(1)}
 &\simeq(-0.022853,-0.013629,\nonumber\\
 &\qquad -0.032471,-0.023247).
 \label{eq:reference_entropy_comparison}
\end{align}
At this reference point, all four values
change sign and the ordering of the two
mixed reductions is reversed.

For $q=1,2$, define
\begin{align}
 I_q(B':C'\mid A)
 &=S_q(AB')+S_q(AC')\nonumber\\
 &\quad-S_q(A)-S_q(AB'C'),
\end{align}
where $B'=B_{\mathrm{II}}$ and
$C'=C_{\mathrm{II}}$.
The corresponding interaction information is
\begin{equation}
 F^{(q)}_{\mathrm{II,II}}
 =I_q(B':C')-I_q(B':C'\mid A).
 \label{eq:entropy_conditional_balance}
\end{equation}
At the reference parameters, the two terms
are
\begin{equation}
 \begin{array}{c|cc}
 &I_q(B':C')&I_q(B':C'\mid A)\\
 \hline
 q=2&0.00205936&0.00127845\\
 q=1&0.00355653&0.02680334
 \end{array}
 \label{eq:reference_conditional_terms}
\end{equation}
in nats. Both terms are nonnegative for
either entropy, but their relative
magnitudes determine different signs
of the interaction information.

For a symplectic occupation $n\to0^+$,
the single-mode entropy contributions obey
\begin{align}
 \ln(1+2n)&=2n+O(n^2),\nonumber\\
 h(n)&=n(1-\ln n)+O(n^2).
 \label{eq:entropy_small_occupation}
\end{align}
The different weights assigned to modes
close to vacuum help explain the dependence
of the interaction information on the
entropy measure.

At fixed $M=M_0$, $s=0.5$, and
$\omega_bM_0=\omega_cM_0=0.05$, numerical
maximization and minimization over the
sampled interval $0.001\leq\lambda\leq0.11$
locate the principal von Neumann local
minima at
\begin{align}
 \lambda_{\mathrm{I,II}}^{(1),\min}
 &\simeq0.047597,\nonumber\\
 \lambda_{\mathrm{II,II}}^{(1),\min}
 &\simeq0.051936.
\end{align}
The corresponding values are
$-0.0136653$ and $-0.0232780$ nats.
The mixed reduction also crosses zero
near $\lambda=0.106731$ and attains a
small positive local maximum of
$4.8295\times10^{-6}$ nats near
$\lambda=0.107642$.

The complementary relation and reconstruction
identity hold for both entropies by purity
and additivity. Exchange symmetry of the
input also ensures equality of the two
mixed information quantities at equal gains.
At compensation in the reference geometry,
the common von Neumann value is approximately
$-0.022461$ nats.

In contrast, the positivity, ordering,
and peak separation proved in the main
text depend on the R\'enyi-2 determinant
formula for the specified Gaussian input.
The corresponding von Neumann results
do not generally satisfy these properties.

\end{document}